\documentclass[aps,prd,reprint,a4paper,showpacs,nofootinbib,superscriptaddress]{revtex4-2}

\usepackage{hyperref}
\hypersetup{
  colorlinks=true,
  linkcolor=magenta,
  citecolor=red,
}

\usepackage{graphicx}
\usepackage{epstopdf}
\usepackage{booktabs}
\usepackage{dcolumn}
\usepackage{bm}
\usepackage{color}
\usepackage{enumitem}
\usepackage{amsmath}
\allowdisplaybreaks
\usepackage{amssymb}

\newcommand{\beq}{\begin{equation}}
\newcommand{\eeq}{\end{equation}}
\newcommand{\bea}{\begin{eqnarray}}
\newcommand{\eea}{\end{eqnarray}}

\usepackage{bbm}
\usepackage{amsfonts}
\usepackage{mathrsfs}
\usepackage{latexsym}
\usepackage{epsfig}
\usepackage{float}
\usepackage{xcolor}

\graphicspath{{}{files/}}

\begin{document}

\title{Gravitational-Wave Signatures of Periodic Zoom-Whirl Orbits around a Dymnikova Black Hole surrounded by a Quintessence-like Environment}

\author{Abhishek Negi}
\email{spacetime122002@gmail.com} 
\affiliation{Department of Allied Sciences (Physics), Graphic Era (Deemed to be University), Dehradun, Uttarakhand 248002, India}

\author{Shubham Kala}
\email{Corresponding author: shubhamkala871@gmail.com} 
\affiliation{Centre for Space Research, North-West University, Potchefstroom 2520,
South Africa}
\affiliation{Department of Allied Sciences (Physics), Graphic Era (Deemed to be University), Dehradun, Uttarakhand 248002, India}

\author{Rashmi Uniyal}
\email{runiyal687@gmail.com}
\affiliation{Department of Physics, Rajendra Singh Rawat Government Degree College, Rajgarhi Road, Barkot 249141, Uttarakhand, India}

\author{Sanjay Pant}
\email{sanjay.pant@dituniversity.edu.in}
\affiliation{Department of Physics, School of Physical Sciences, DIT University, Mussoorie-Diversion Road, Makkawala, Dehradun, Uttarakhand 248009, India}

\begin{abstract}
We investigate equatorial timelike motion of massive test particles and the associated gravitational radiation in the spacetime of a Dymnikova regular black hole surrounded by a quintessence-like environment, modeled as a Kiselev-type anisotropic fluid. We examine how the environment parameter $\bar{c}$ influences circular orbits, including the innermost stable circular orbit (ISCO), the specific energy, and the specific angular momentum. We show that, for every core radius compatible with a horizon, the de Sitter core is exponentially suppressed at the radii probed by bound orbits, so that the orbital and radiative signatures are controlled by $\bar{c}$. Periodic timelike trajectories are constructed using the rational winding number $q$ and classified by the integer triplet $(z,w,v)$, which characterizes their zoom-whirl topology. We investigate how the quintessence-like environment modifies the orbital parameters and periodicity while preserving the rational closure conditions, and find that increasing $\bar{c}$ enlarges the periodic orbits and lengthens their periods. We then compute numerical-kludge gravitational waveforms for the periodic orbits and analyze the resulting harmonic spectra and characteristic strain. For a representative extreme-mass-ratio inspiral, the harmonic power peaks near 5 mHz, within the most sensitive band of LISA, Taiji, and TianQin, and the signal-to-noise ratios accumulated over about one week reach several tens for LISA and TianQin and more than one hundred for Taiji. We also show that radiation reaction makes these near-separatrix configurations short-lived and that the $\bar{c}$-induced frequency shift is degenerate with the black hole mass. These findings connect the strong-field orbital dynamics of a Dymnikova black hole in a quintessence-like environment with its potential gravitational-wave signatures.
\end{abstract}

\maketitle

\section{Introduction}
\label{sec:intro}
Black holes offer a natural setting in which gravity can be tested in its strong-field regime. Since the first detections of gravitational waves from coalescing compact binaries, it has become possible to study the dynamics of black hole systems directly and to confront general relativity with observations made under extreme gravitational conditions~\cite{LIGOScientific:2016vbw,LIGOScientific:2016aoc,LIGOScientific:2016vlm,LIGOScientific:2016emj,LIGOScientific:2017bnn,LIGOScientific:2017vox,LIGOScientific:2017ycc,LIGOScientific:2018mvr}. The planned space-based observatories LISA, Taiji and TianQin~\cite{LISA:2017pwj,Hu:2017mde,TianQin:2015yph,Gong:2021gvw,Bian:2025ifp} will extend these observations to the low-frequency band, in which extreme-mass-ratio inspirals (EMRIs) are among the most important sources~\cite{Hughes:2000ssa,Amaro-Seoane:2012lgq,Babak:2017tow,Glampedakis:2005hs}. In an EMRI, a stellar-mass compact object spirals through the strong field of a massive black hole, and the emitted waveform encodes detailed information on the geometry of the central spacetime~\cite{Hughes:2000ssa,Glampedakis:2005hs}. This sensitivity to the background geometry also makes EMRIs promising probes of additional fields and of possible deviations from the Kerr metric~\cite{Maselli:2021men,Liang:2022gdk}. The bound motion in the strong-field region of a black hole displays a rich orbital structure, which includes precessing, periodic and separatrix orbits. Among these, highly precessing orbits with zoom-whirl behavior have attracted particular interest. Such orbits can be classified through rational ratios of the fundamental orbital frequencies, and the associated strong-field dynamics may leave distinctive imprints on the emitted gravitational radiation~\cite{Levin:2008mq,Rana:2019bsn,Levin:2009sk,Healy:2009zm}. The link between these relativistic orbits and the resulting waveform can be explored with the numerical-kludge scheme developed for EMRIs~\cite{Babak:2006uv}. These developments have motivated extensive studies of bound orbits and their gravitational-wave signatures in spacetimes beyond Kerr, including black holes in modified gravity, quantum-corrected and hairy black holes, and black holes altered by their astrophysical environment~\cite{Tu:2023xab,Li:2024tld,Haroon:2025rzx,Yang:2024lmj,Zhao:2024exh,Junior:2024tmi,Guo:2025scs,Choudhury:2025qsh,Chen:2025aqh,Lu:2025xlp,Ahmed:2025shr,Zhang:2025wni,Alloqulov:2025dqi,Sharipov:2025yfw,Ahmed:2025azu,Zare:2025aek,Wang:2025wob,Alloqulov:2025bxh,Lu:2025cxx,Wang:2025hla,Wang:2026ncv}.

EMRIs are especially well suited to such tests because they sample the strong-field region over a very large number of orbits. For mass ratios between $10^{-7}$ and $10^{-4}$, the compact object completes of order $10^{4}$ to $10^{5}$ cycles while the signal lies in the LISA band, so that even small shifts in the orbital frequencies build up into large phase differences in the waveform~\cite{Babak:2017tow,Katz:2021yft}. Depending on the astrophysical population model, LISA is expected to detect from a few to a few thousand EMRIs per year~\cite{Babak:2017tow}. For the detected systems, intrinsic parameters such as the redshifted masses, the spin of the central black hole and the orbital eccentricity are expected to be recovered with fractional errors of $10^{-6}$ to $10^{-4}$, whereas the luminosity distance should be determined to about $10\%$ and the sky position to within a few square degrees~\cite{Babak:2017tow}. LISA was formally adopted by ESA in January 2024~\cite{Colpi:2024xhw}, and Taiji and TianQin are designed to operate in a millihertz band that overlaps with that of LISA~\cite{Gong:2021gvw}. It is therefore natural to ask how the same EMRI signal would appear in each of the three detectors. Modeling these signals accurately is nonetheless demanding. Templates of sufficient accuracy for LISA are expected to require gravitational self-force theory at second order in the mass ratio, and the first waveforms at this order have recently been obtained for quasicircular inspirals~\cite{Wardell:2021fyy}. Fast relativistic frameworks can now produce templates with their full harmonic content on timescales compatible with data analysis~\cite{Chua:2020stf,Katz:2021yft}. Kludge waveforms, which couple a relativistic trajectory to quadrupole emission, nevertheless remain a standard tool in exploratory work, since they reproduce the main phenomenology at modest computational cost~\cite{Barack:2003fp,Babak:2006uv}. A further complication is that astrophysical black holes are not isolated but are surrounded by matter. Barausse \textit{et al.} found that, although environmental effects are negligible for most space-based sources, this does not hold for all EMRIs, and that uncertainty about the surrounding matter limits the precision with which strong-field deviations from general relativity can be constrained~\cite{Barausse:2014tra}. Determining how a particular background geometry, such as the Kiselev term considered in this work, alters EMRI observables is therefore relevant in two respects: as a probe of the black hole environment, and as a potential source of systematic error in tests of gravity.

Periodic orbits play a special role in this program. Generic bound orbits lie arbitrarily close to periodic ones, and an adiabatic inspiral can be viewed as a slow passage through a sequence of them. Periodic orbits therefore provide a natural skeleton for EMRI dynamics and its resonances~\cite{Levin:2008mq,Grossman:2011im}. The combination of the $(z,w,v)$ taxonomy with numerical-kludge waveforms has become a standard tool, and the literature has grown rapidly in the past year. Recent studies cover Schwarzschild-like black holes embedded in generalized Dehnen-type, Hernquist, and exponential-density dark-matter halos~\cite{Shokirov:2026dehnen,Heidari:2026hern,Alipour:2026esm}. They also cover a Schwarzschild--Bertotti--Robinson black hole in a uniform magnetic field~\cite{Xamidov:2026sbr}, a non-commutative Schwarzschild black hole~\cite{Heidari:2026nc}, and a Bonanno--Reuter regular black hole from asymptotically safe gravity~\cite{Alipour:2026br}. Further examples include the non-rotating Destounis--Suvorov--Kokkotas spacetime~\cite{Hua:2026dsk} and rotating Kerr-like backgrounds~\cite{Li:2025rgkerr,Yang:2026rotlqg}.

The Dymnikova black hole is a regular black hole solution with a nonsingular de Sitter-like core that replaces the central curvature singularity of the usual Schwarzschild geometry~\cite{Dymnikova:1992ux}. The spacetime is sourced by an effective matter distribution that has a vacuum-like equation of state around the center and changes smoothly to asymptotically Schwarzschild behavior at large radii~\cite{Vertogradov:2024seh,Vertogradov:2025snh,Wang:2026jvo}. We embed this black hole in the anisotropic Kiselev fluid~\cite{Kiselev:2002dx,Macedo:2025quint}, which is commonly called quintessence although it is neither a perfect fluid nor quintessence in the cosmological sense~\cite{Visser:2019kiselev}; we therefore refer to it as a quintessence-like environment. The Kiselev term modifies the effective potential away from the core and therefore changes the location of the separatrix, the turning points, and the periods of zoom-whirl orbits. A regular black hole surrounded by such a fluid thus provides a simple setting in which to ask which of the two modifications, the core or the environment, actually leaves an imprint on the strong-field orbital dynamics and on the emitted gravitational radiation.

These investigations point to the emergence of two characteristic trends. First, environmental contributions such as dark-matter halos tend to enlarge the bound-orbit region and the periodic orbits. Modifications intrinsic to the compact object, such as charge, non-commutativity, or short-distance quantum corrections, tend to shrink them~\cite{Alipour:2026esm}. Second, orbits with the same $(z,w,v)$ topology can differ markedly in the radiation they emit~\cite{Wang:2026ncv}, so topology alone does not fix the signal. Most studies characterize the radiation through time-domain waveforms. Only some extend the analysis to frequency-domain spectra and characteristic strain compared with detector sensitivity curves~\cite{Yang:2024lmj,Alipour:2026br,Ali:2026magq}. Because an exactly closed orbit produces a strictly periodic waveform, its spectrum is a discrete harmonic comb whose coherent signal-to-noise ratio can be computed directly. In this work, we follow this route for LISA, Taiji, and TianQin, and we estimate how long such a comb remains coherent once radiation reaction is taken into account. The Kiselev term belongs to the environmental class above, whereas the de Sitter core is a modification intrinsic to the compact object. We find that, for every core radius compatible with a horizon, the core correction is exponentially suppressed at the radii probed by bound orbits, so that the orbital and radiative signatures are controlled by the Kiselev term alone, and that this term enlarges the periodic orbits, in line with the environmental trend.

The paper is organized as follows. Section~\ref{sec:metric} presents the spacetime geometry of a Dymnikova black hole surrounded by a quintessence-like environment. Section~\ref{sec:geodesics} is devoted to the analysis of timelike geodesics and particle motion, with particular emphasis on the effective potential and orbital dynamics. Section~\ref{sec:orbits} investigates periodic orbits, including their zoom-whirl characteristics. Section~\ref{sec:waveforms} explores the gravitational-wave signatures associated with these periodic orbits. Section~\ref{sec:spectra} examines the corresponding harmonic spectra and characteristic strain, followed by an assessment of their detectability with spaceborne gravitational-wave observatories. Finally, Section~\ref{sec:concl} summarizes the main findings and presents the concluding remarks, and Appendix~\ref{app:checks} examines the robustness of the results with respect to the core radius, the equation-of-state parameter, and the escape threshold.


\section{Spacetime Geometry}
\label{sec:metric}

We consider a static, spherically symmetric black hole described by the general line element in Schwarzschild-like coordinates $(t, r, \theta, \phi)$:
\begin{equation}
ds^2 = -f(r)\,dt^2 + \frac{dr^2}{f(r)} + r^2\left(d\theta^2 + \sin^2\theta\,d\phi^2\right),
\label{eq:metric}
\end{equation}
where the metric lapse function $f(r)$ represents a regular Dymnikova geometry~\cite{Dymnikova:1992ux} immersed in a quintessence-like environment via the Kiselev ansatz~\cite{Kiselev:2002dx,Macedo:2025quint}
\begin{equation}
f(r) = 1 - \frac{r_g}{r}\left(1 - e^{-r^3/r_*^3}\right) - \frac{r_g\,\bar{c}}{r^{3w_q+1}}.
\label{eq:lapse}
\end{equation}
Here, $r_g = 2GM/c^2 = 2M$ denotes the Schwarzschild gravitational radius in geometric units ($G = c = 1$), and $r_* \equiv (r_g r_0^2)^{1/3} = (2M r_0^2)^{1/3}$ is the characteristic core transition scale determined by the de Sitter core radius $r_0$. The parameter $w_q$ is the equation-of-state parameter of the Kiselev fluid, restricted to $-1 < w_q < -1/3$, the range conventionally associated with quintessence; in this range the fluid satisfies the dominant energy condition. We write $w_q$ to distinguish it from the whirl number $w$ introduced in Sec.~\ref{sec:orbits}. The normalization constant $\bar{c} \ge 0$ sets the strength of the surrounding fluid and is referred to below as the environment parameter. Because the factor $r_g$ has been extracted, $\bar{c}$ has dimensions of $[\mathrm{length}]^{3w_q}$, i.e., it is measured in units of $M^{3w_q}$ ($M^{-2}$ for $w_q=-2/3$). Numerical values of $\bar{c}$ are quoted in units with $M=1$ throughout.

The energy-momentum tensor of the Kiselev-type anisotropic fluid is anisotropic and diagonal~\cite{Kiselev:2002dx}
\begin{equation}
(T^\mu_\nu)^{(Q)} = \text{diag}\left(-\rho_Q,\, p_r,\, p_\perp,\, p_\perp\right),
\end{equation}
satisfying the equation-of-state relations $p_r = -\rho_Q$ and $p_\perp = \frac{1}{2}(3w_q+1)\rho_Q$, with the energy density falling off radially as $\rho_Q \propto r^{-3(1+w_q)}$. The pressure is anisotropic, and only its angular average obeys $\bar p=(p_r+2p_\perp)/3=w_q\rho_Q$. 
The surrounding matter is modeled using the Kiselev anisotropic-fluid prescription~\cite{Kiselev:2002dx,Macedo:2025quint}. Although it is conventionally termed quintessence in the black-hole literature, it is distinct from a cosmological quintessence scalar field~\cite{Visser:2019kiselev}. Here, ``quintessence-like environment'' specifically denotes this effective anisotropic matter distribution, with unequal radial and tangential pressures.

For our baseline analysis, we adopt $w_q=-2/3$, for which the Kiselev contribution to the lapse function reduces to a linear radial term,
\begin{equation}
-\frac{r_g\,\bar{c}}{r^{3w_q+1}} = -2M\bar{c}\,r, \qquad (w_q = -2/3).
\label{eq:quint_w23}
\end{equation}
This term represents an effective repulsive contribution arising from the surrounding anisotropic-fluid distribution, modifying the large-radius gravitational behavior of the Dymnikova spacetime. Although its repulsive character is qualitatively reminiscent of the cosmological-constant effect, its linear radial dependence is fundamentally different from the quadratic radial contribution in Schwarzschild--de Sitter spacetime.

Three properties of this geometry are important for what follows. First, the spacetime is not asymptotically flat. For $\bar{c}>0$, $f(r)$ has, in addition to the inner and event horizons, an outer cosmological-type horizon at $r_c\simeq4998\,M$ for $\bar{c}=10^{-4}$ and $r_c\simeq2498\,M$ for $\bar{c}=2\times10^{-4}$ (about $25\,\mathrm{AU}$ for $M=10^{6}\,M_\odot$). Second, the Misner-Sharp mass $m_{\rm MS}(r)=r[1-f(r)]/2$, which outside the core reduces to $m_{\rm MS}(r)\simeq M(1+\bar{c}\,r^{2})$, grows with radius. For $\bar{c}=2\times10^{-4}$ it exceeds $M$ by $2\%$ at $r=10\,M$ and by $11\%$ at $r=23.7\,M$, the largest apoapsis considered below; the corresponding energy density at $r=10\,M$ is about $2\times10^{3}\,\mathrm{kg\,m^{-3}}$ for $M=10^{6}\,M_\odot$, compared with about $6\times10^{-27}\,\mathrm{kg\,m^{-3}}$ for the cosmological dark-energy density. The values of $\bar{c}$ adopted here therefore describe a dense local environment rather than cosmological dark energy. 

With the adopted values of $\bar{c}$, we thus restrict our orbital analysis to a finite radial domain containing the bound trajectories considered in this work. For the purpose of estimating gravitational-wave amplitudes at the detector, we adopt a phenomenological prescription in which the surrounding matter distribution is assumed to be confined to a sufficiently large but finite region. Beyond this region, the spacetime is assumed to approach the propagation background, which is used to define the luminosity distance $D_L$ in Sec.~\ref{sec:waveforms}.

In the present analysis, we do not construct an explicit junction between these two geometries. In particular, continuity of the induced metric and extrinsic curvature across a matching hypersurface, together with the possible contribution of a surface stress-energy tensor, has not been investigated. We therefore neglect additional propagation effects associated with the transition region and treat the luminosity distance as an externally specified source-to-observer distance.

The gravitational-wave estimates presented below should accordingly be interpreted as estimates of the radiation generated by the local orbital dynamics under this idealized propagation prescription.

Third, the de Sitter core has no dynamical effect in the region probed by bound orbits. The core enters the lapse only through the factor $e^{-r^3/r_*^3}$ with $r_*^3=2Mr_0^2$. For the baseline value $r_0=0.3\,M$ this factor is about $5\times10^{-20}$ at the event horizon, $5\times10^{-66}$ at the photon sphere, and $10^{-211}$ at the smallest periapsis in our catalogs, $r_p\simeq4.44\,M$. Horizons exist only for $r_0\lesssim1.14\,M$, and even at this limit the factor is about $3\times10^{-5}$ at $r=3\,M$ and $2\times10^{-15}$ at $r=4.44\,M$ [see Fig.~\ref{fig:supp}(a)]. Consequently, for any Dymnikova black hole with a horizon, the bound orbits, periods, and waveforms computed below coincide with those of a Schwarzschild black hole in the same Kiselev background to well within our numerical accuracy, and the $\bar{c}=0$ results reproduce the Schwarzschild values. The core changes the geometry only inside the event horizon, where it removes the curvature singularity and produces an inner horizon at $r_-\simeq0.313\,M$ for $r_0=0.3\,M$.

\section{Timelike Geodesics and Particle Motion}
\label{sec:geodesics}

The orbital motion of an uncharged, non-spinning test body of rest mass $m$ (where $m \ll M$) in the equatorial plane ($\theta = \pi/2$, $\dot{\theta} = 0$) is governed by the timelike geodesic Lagrangian:
\begin{equation}
\mathcal{L} = \frac{1}{2}g_{\mu\nu}\dot{x}^\mu\dot{x}^\nu = \frac{1}{2}\left[-f(r)\,\dot{t}^2 + \frac{\dot{r}^2}{f(r)} + r^2\,\dot{\phi}^2\right],
\label{eq:lagrangian}
\end{equation}
where an overdot denotes differentiation with respect to the proper time $\tau$ of the orbiting body. Because the metric coefficients are independent of the coordinates $t$ and $\phi$, the spacetime admits two Killing vectors ($\xi^\mu = \partial_t$ and $\eta^\mu = \partial_\phi$), giving rise to two constants of motion:
\begin{equation}
E \equiv -\frac{p_t}{m} = f(r)\,\dot{t}, \qquad L \equiv \frac{p_\phi}{m} = r^2\,\dot{\phi},
\label{eq:conserved}
\end{equation}
representing the specific energy and specific orbital angular momentum, respectively. Because the spacetime is not asymptotically flat, $E$ is the conserved quantity associated with $\partial_t$ normalized as in Eq.~\eqref{eq:metric}; it is not the energy measured at infinity, and whether an orbit is bound is decided by the effective-potential barriers rather than by the condition $E<1$. Substituting these conserved quantities into the four-velocity normalization $u^\mu u_\mu = -1$ yields the first-order radial equation of motion:
\begin{equation}
\dot{r}^2 = E^2 - V_{\rm eff}(r, L),
\label{eq:radial_eom}
\end{equation}
where the effective potential $V_{\rm eff}(r, L)$ is defined as
\begin{equation}
V_{\rm eff}(r, L) \equiv f(r)\left(1 + \frac{L^2}{r^2}\right).
\label{eq:veff}
\end{equation}
Differentiating Eq.~\eqref{eq:veff} with respect to $r$ yields the radial potential gradient:
\begin{equation}
\frac{dV_{\rm eff}}{dr} = f'(r)\left(1 + \frac{L^2}{r^2}\right) - \frac{2L^2}{r^3}f(r).
\label{eq:dveff}
\end{equation}
The circular orbits correspond to the extrema of the effective potential, $dV_{\rm eff}/dr = 0$. For a given circular orbital radius $r$, the required angular momentum and energy are given analytically by
\begin{equation}
L_c^2(r) = \frac{r^3 f'(r)}{2f(r) - r f'(r)}, \qquad E_c^2(r) = \frac{2f^2(r)}{2f(r) - r f'(r)}.
\label{eq:circular_param}
\end{equation}
The denominator vanishes at $2f(r) - r f'(r) = 0$, which corresponds to the circular photon sphere $r_{\rm ph}$ (for our baseline parameters, $r_{\rm ph} \approx 3.0018\,M$). Real, physical circular timelike orbits require $2f(r) - r f'(r) > 0$ and are therefore restricted to radii $r > r_{\rm ph}$. The innermost stable circular orbit (ISCO), $r_{\rm isco}$, marks the transition between stable and unstable circular orbits and satisfies $dV_{\rm eff}/dr = d^2V_{\rm eff}/dr^2 = 0$, or equivalently $dL_c^2/dr=0$.

Table~\ref{tab:circular} lists the horizons, the photon-sphere radius, and the ISCO parameters for the three values of $\bar{c}$ used in this work. Increasing $\bar{c}$ moves the event horizon, the photon sphere, and the ISCO slightly outward and lowers both $E_{\rm isco}$ and $L_{\rm isco}$. Because the Kiselev term is repulsive, stable circular orbits also have an outer limit. An outermost stable circular orbit (OSCO), at which $L_c^2(r)$ reaches a maximum, exists at $r_{\rm osco}\simeq56.7\,M$ for $\bar{c}=10^{-4}$ and $r_{\rm osco}\simeq39.8\,M$ for $\bar{c}=2\times10^{-4}$. It lies inside the radius $r=\bar{c}^{-1/2}$ at which the attraction of the black hole is balanced by the Kiselev term. All orbits considered below lie well inside this region.

\begin{table}[t]
\centering
\caption{Inner horizon $r_-$, event horizon $r_h$, photon sphere $r_{\rm ph}$, ISCO parameters, outermost stable circular orbit $r_{\rm osco}$, and outer horizon $r_c$ for $M=1$, $r_0=0.3\,M$, and $w_q=-2/3$. For $\bar{c}=0$ the exterior values coincide with those of Schwarzschild.}
\label{tab:circular}
\begin{ruledtabular}
\begin{tabular}{lccc}
 & $\bar{c}=0$ & $\bar{c}=10^{-4}$ & $\bar{c}=2\times10^{-4}$ \\
\hline
$r_-/M$ & $0.3128$ & $0.3128$ & $0.3128$ \\
$r_h/M$ & $2.0000$ & $2.0008$ & $2.0016$ \\
$r_{\rm ph}/M$ & $3.0000$ & $3.0009$ & $3.0018$ \\
$r_{\rm isco}/M$ & $6.0000$ & $6.0220$ & $6.0447$ \\
$L_{\rm isco}/M$ & $3.4641$ & $3.4599$ & $3.4557$ \\
$E_{\rm isco}$ & $0.94281$ & $0.94168$ & $0.94054$ \\
$r_{\rm osco}/M$ & -- & $56.75$ & $39.79$ \\
$r_c/M$ & -- & $4998.0$ & $2498.0$ \\
\end{tabular}
\end{ruledtabular}
\end{table}

\section{Periodic Orbits}
\label{sec:orbits}

To classify bound timelike trajectories, we employ the rational winding number formalism developed by Levin and Perez-Giz~\cite{Levin:2008mq}. For a bound orbit oscillating between the periapsis $r_p$ (inner turning point $r_1$) and apoapsis $r_a$ (outer turning point $r_2$), the proper time required to complete one radial oscillation is
\begin{equation}
T_r = 2 \int_{r_1}^{r_2}
\frac{dr}{\sqrt{E^2 - V_{\rm eff}(r,L)}}.
\label{eq:radial_period}
\end{equation}
During this radial cycle, the total accumulated azimuthal angle is
\begin{equation}
\Delta\phi =
2 \int_{r_1}^{r_2}
\frac{L/r^2}{\sqrt{E^2 - V_{\rm eff}(r,L)}}\,dr.
\label{eq:deltaphi}
\end{equation}
The relativistic periapsis advance per radial period is characterized by the winding number
\begin{equation}
q \equiv \frac{\Delta\phi}{2\pi}-1.
\label{eq:q_def}
\end{equation}
A bound orbit is closed in the orbital plane if and only if its azimuthal advance over a finite integer number of radial oscillations is an integer multiple of $2\pi$. This condition requires the winding number to be rational and allows it to be expressed in terms of three integers $(z,w,v)$:
\begin{equation}
q=w+\frac{v}{z},
\label{eq:q_rational}
\end{equation}
where $z\geq1$ denotes the zoom number, $w\geq0$ denotes the whirl number, and $v\in\{0,1,\ldots,z-1\}$ denotes the vertex number, with $\gcd(z,v)=1$ for $z>1$. The zoom number specifies the number of radial oscillations required for closure, while the whirl number characterizes the integer contribution to the relativistic azimuthal advance per radial cycle. The vertex number determines the ordering of the orbital leaves. For $v=0$, the coprimality condition is satisfied only for $z=1$, so the corresponding closed orbits are represented by the triplets $(1,w,0)$.

After $z$ radial oscillations, the total accumulated proper time is $\tau_{\rm closed}=zT_r$, and the total azimuthal displacement becomes
\begin{equation}
\Delta\phi_{\rm total}
=z\Delta\phi
=2\pi(z+zw+v)\in2\pi\mathbb{Z},
\label{eq:closure_condition}
\end{equation}
which guarantees geometrical closure in the orbital plane. The corresponding coordinate-time period, denoted by $T_{\rm coord}$, is obtained by integrating the temporal component of the geodesic equations over the same closed trajectory. Since the coordinate-time and proper-time periods are generally different, we distinguish them explicitly throughout the numerical analysis.

\begin{figure*}[t]
\centering
\includegraphics[width=\linewidth]{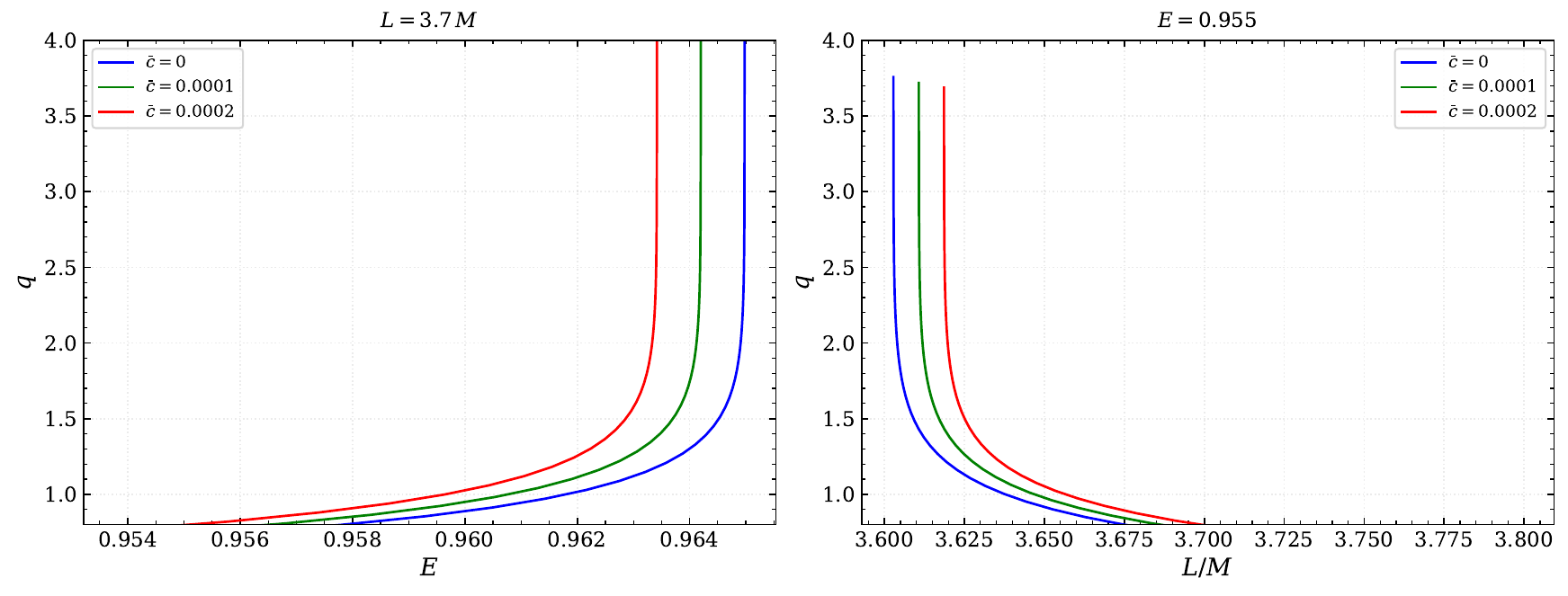}
\caption{Rational winding number $q$ as a function of specific energy $E$ at fixed angular momentum $L=3.70\,M$ (left panel) and as a function of specific angular momentum $L$ at fixed energy $E=0.955$ (right panel), for environment parameters $\bar c=0$ (blue), $10^{-4}$ (green), and $2\times10^{-4}$ (red). The remaining parameters are $M=1$, $w_q=-2/3$, and $r_0=0.3\,M$.}
\label{fig:q_vs_E_L}
\end{figure*}

The dependence of the winding number on the specific energy $E$ and angular momentum $L$ is shown in Fig.~\ref{fig:q_vs_E_L} for three values of the environment parameter, $\bar c=0$, $10^{-4}$, and $2\times10^{-4}$. The left panel presents $q$ as a function of $E$ at fixed angular momentum $L=3.70\,M$, whereas the right panel displays its dependence on $L$ at fixed energy $E=0.955$. These relations provide the basis for identifying the rational winding numbers required to construct closed periodic trajectories and for examining how the quintessence-like environment modifies their orbital parameters.

For fixed angular momentum $L=3.70\,M$, the winding number exhibits distinct behavior near the boundaries of the bound-orbit domain. As the energy approaches the minimum value associated with a stable circular orbit, the radial excursion vanishes, and $q$ approaches the corresponding epicyclic limit. As the energy increases toward the separatrix energy $E_{\rm sep}$, the periapsis approaches the unstable circular-orbit radius associated with the inner effective-potential barrier. The radial motion then slows significantly near the unstable orbit, increasing the accumulated azimuthal angle during each radial oscillation. Consequently, the winding number grows without bound in the separatrix limit. For a nondegenerate unstable circular orbit, the leading behavior is logarithmic and can be written schematically as
\begin{equation}
q(E)\sim
-A\ln\left(E_{\rm sep}-E\right)+B,
\label{eq:q_divergence}
\end{equation}
where $A>0$ and $B$ depend on the local structure of the effective potential and the orbital parameters. The divergence reflects the increasing time spent near the unstable circular orbit as the trajectory approaches the separatrix.

The curves in Fig.~\ref{fig:q_vs_E_L} also reveal a dependence on the environment parameter. Increasing $\bar c$ modifies the effective potential and shifts the relationship between the orbital energy and the accumulated azimuthal advance. The resulting changes in $q$ indicate that the background spacetime influences the location of the separatrix and the amount of relativistic precession accumulated during a radial cycle. The magnitude and direction of this shift depend on the energy, angular momentum, and corresponding turning points; therefore, the winding-number curves provide a direct numerical characterization of the effect of the quintessence-like environment on the bound-orbit dynamics.

At fixed energy $E=0.955$, the winding number likewise varies with angular momentum and increases as the orbit approaches the relevant separatrix. In this case, the limiting angular momentum depends on the environment parameter, with the numerical results indicating a shift from $L_{\rm sep}\simeq3.6028\,M$ at $\bar c=0$ (the Schwarzschild value) through $L_{\rm sep}\simeq3.6107\,M$ at $\bar c=10^{-4}$ to $L_{\rm sep}\simeq3.6186\,M$ at $\bar c=2\times10^{-4}$. This behavior demonstrates that even relatively small changes in the background parameter can modify the angular momentum required to approach the unstable-orbit regime. The rapid variation of $q$ near the separatrix also implies that high numerical precision is required when determining the orbital parameters corresponding to a prescribed rational winding number.

\begin{figure*}[t]
\centering
\includegraphics[width=\linewidth]{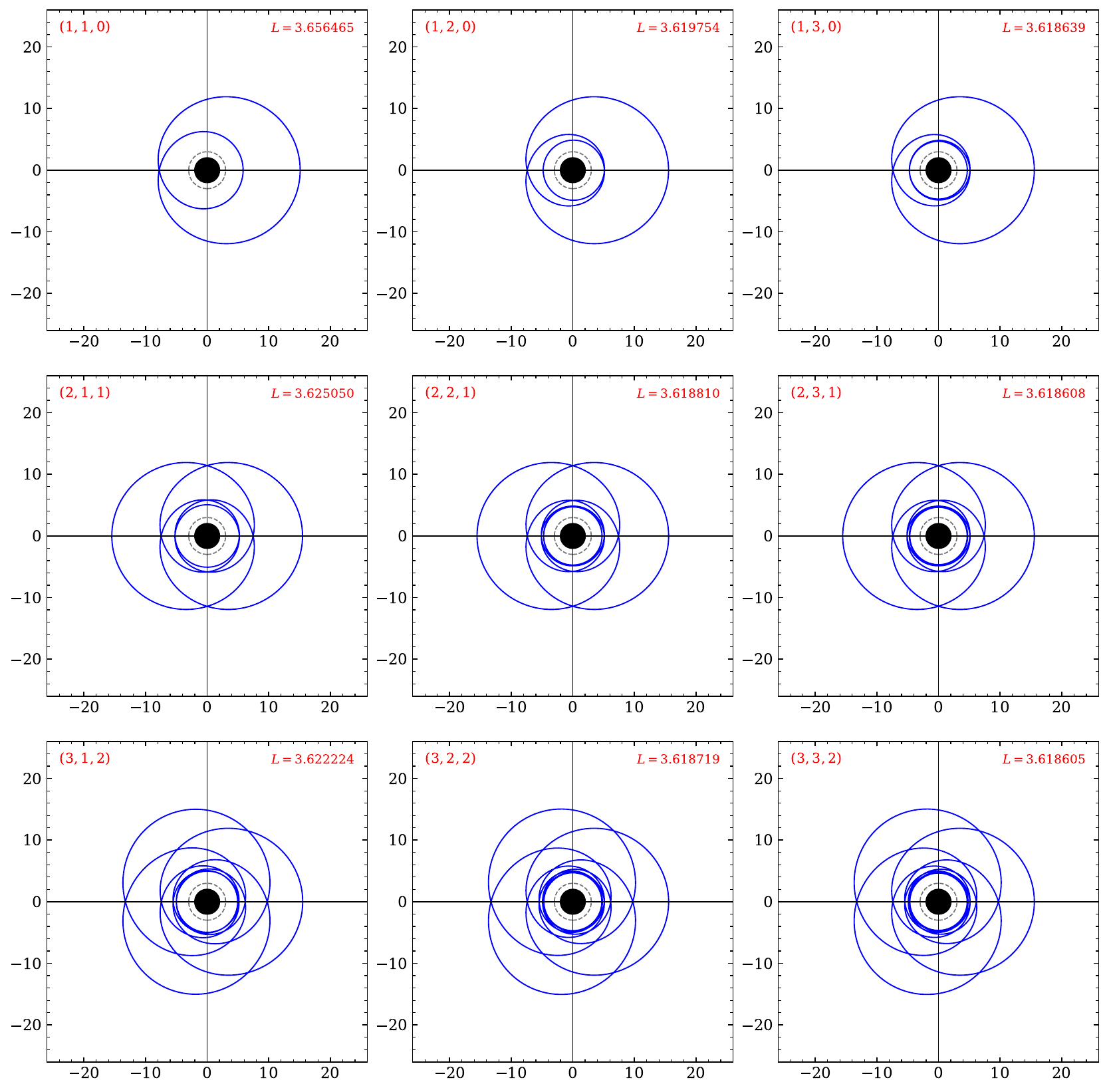}
\caption{Periodic timelike zoom-whirl orbits in the equatorial plane $(x,y)$ around a Dymnikova black hole surrounded by a quintessence-like environment, at fixed specific energy $E=0.955$. The parameters are $\bar c=2\times10^{-4}$, $w_q=-2/3$, $r_0=0.3\,M$, and $M=1$. The black filled disk represents the event horizon at $r_h=2.0016\,M$, while the dashed circle marks the photon sphere at $r_{\rm ph}=3.0018\,M$. The angular momentum associated with each orbit is indicated in the corresponding panel and listed in Table~\ref{tab:orbits_fixed_E}.}
\label{fig:orbits_fixed_E}
\end{figure*}

Using this rational winding-number condition, we construct a catalog of closed zoom-whirl trajectories at fixed specific energy $E=0.955$ for the baseline environment parameter $\bar c=2\times10^{-4}$. The results are summarized in Table~\ref{tab:orbits_fixed_E}, while the corresponding orbital geometries are displayed in Fig.~\ref{fig:orbits_fixed_E}. The catalog includes combinations of $z\in\{1,2,3\}$ and $w\in\{1,2,3\}$, with the vertex number selected to satisfy the closure condition. For each configuration, the angular momentum is determined numerically so that the resulting winding number matches the prescribed rational value.

\begin{table*}[t]
\centering
\caption{Periodic orbit catalog at fixed specific energy $E=0.955$ for the baseline environment parameter $\bar c=2\times10^{-4}$, with $M=1$, $r_0=0.3\,M$, and $w_q=-2/3$. The triplets $(z,w,v)$ identify the closed trajectories shown in Fig.~\ref{fig:orbits_fixed_E}. The values of $L/M$ are rounded; the closure errors refer to the full-precision values.}
\label{tab:orbits_fixed_E}
\begin{ruledtabular}
\begin{tabular}{ccccccc}
$(z,w,v)$ & $q$ & $L/M$ & $r_p/M$ & $r_a/M$ & $T_{\rm coord}/M$ & Closure Error \\
\hline
$(1,1,0)$ & $1.00000$ & $3.65646511$ & $5.8425$ & $15.0997$ & $376.454$ & $2.5\times10^{-12}$ \\
$(1,2,0)$ & $2.00000$ & $3.61975360$ & $4.8140$ & $15.5419$ & $437.743$ & $6.7\times10^{-11}$ \\
$(1,3,0)$ & $3.00000$ & $3.61863913$ & $4.6745$ & $15.5546$ & $500.628$ & $4.7\times10^{-09}$ \\
$(2,1,1)$ & $1.50000$ & $3.62504998$ & $5.0681$ & $15.4809$ & $813.325$ & $1.8\times10^{-11}$ \\
$(2,2,1)$ & $2.50000$ & $3.61880977$ & $4.7152$ & $15.5526$ & $938.281$ & $6.2\times10^{-10}$ \\
$(2,3,1)$ & $3.50000$ & $3.61860817$ & $4.6574$ & $15.5549$ & $1064.276$ & $1.2\times10^{-08}$ \\
$(3,1,2)$ & $1.66667$ & $3.62222396$ & $4.9543$ & $15.5135$ & $1250.883$ & $1.8\times10^{-10}$ \\
$(3,2,2)$ & $2.66667$ & $3.61871931$ & $4.6975$ & $15.5537$ & $1438.894$ & $4.0\times10^{-09}$ \\
$(3,3,2)$ & $3.66667$ & $3.61860519$ & $4.6543$ & $15.5550$ & $1627.929$ & $2.4\times10^{-07}$ \\
\end{tabular}
\end{ruledtabular}
\end{table*}

The trajectories in Fig.~\ref{fig:orbits_fixed_E} exhibit the characteristic geometrical structures associated with rational winding numbers. For $z=1$, the orbit closes after a single radial oscillation and forms a single-leaf pattern. Increasing the whirl number from $w=1$ to $w=3$ changes the winding number from $q=1$ to $q=3$ and produces increasingly pronounced azimuthal motion near periapsis. The corresponding periapsis decreases from $r_p\simeq5.84\,M$ to $r_p\simeq4.67\,M$, whereas the apoapsis remains close to $15.5\,M$. This behavior reflects the approach toward the unstable-orbit regime, in which the trajectory spends an increasing fraction of its radial cycle near the inner effective-potential barrier.

For $z\geq2$, closure requires multiple radial oscillations before the particle returns to its initial phase-space configuration. The $(2,1,1)$ orbit, with $q=3/2$, forms a two-leaf pattern, while the $(3,1,2)$ orbit, with $q=5/3$, produces a three-leaf configuration. Increasing the whirl number at fixed zoom number introduces additional azimuthal revolutions near each periapsis passage, while the overall geometry continues to be determined by the rational relationship between the radial and azimuthal frequencies. The corresponding coordinate-time periods increase with both the number of radial oscillations required for closure and the amount of azimuthal motion accumulated near periapsis.

A notable feature of the fixed-energy catalog is the clustering of the required angular momentum values near the separatrix. As the whirl number increases, the winding number can change substantially while the angular momentum changes by only a small amount. For example, at $z=1$, increasing $w$ from $2$ to $3$ changes the angular momentum from $L=3.61975360\,M$ to $L=3.61863913\,M$. At $z=3$, the corresponding change is even smaller, reflecting the rapid growth of the winding number as the separatrix is approached. This sensitivity requires high numerical precision in the determination of $L$ and in the integration of the geodesic equations. The closure errors reported in Table~\ref{tab:orbits_fixed_E}, defined as
\begin{equation}
\epsilon_{\rm cl}
=
\left|
\Delta\phi_{\rm total}
-
2\pi(z+zw+v)
\right|,
\end{equation}
remain below $2.5\times10^{-7}$ for all listed configurations. These residuals provide a numerical measure of the agreement between the integrated azimuthal displacement and the prescribed closure condition. Because $|dq/dL|$ grows from about $7$ for the $(1,1,0)$ orbit to about $7.5\times10^{4}$ for the $(3,3,2)$ orbit, reproducing these closure errors requires $L$ to roughly thirteen significant figures. The eight-decimal values listed in Table~\ref{tab:orbits_fixed_E} reproduce the tabulated turning points and periods, but give closure errors of up to $\sim10^{-3}$ for the highest-whirl orbits; the full-precision values are available from the authors on request.

\begin{figure*}[t]
\centering
\includegraphics[width=\linewidth]{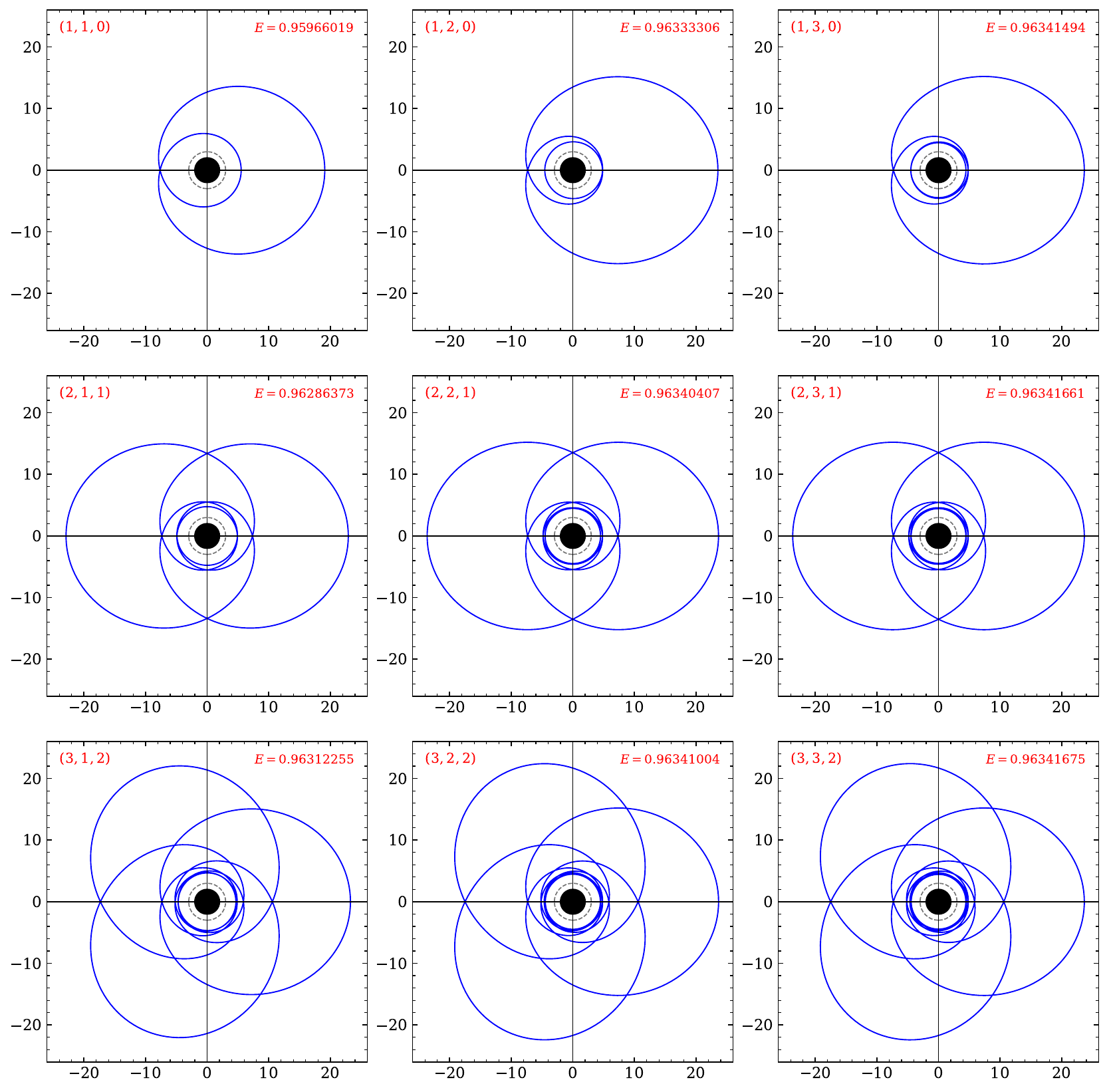}
\caption{Periodic timelike zoom-whirl orbits at fixed angular momentum $L=3.70\,M$, below the escape threshold $L_{\rm esc}=3.78584\,M$. The parameters are $\bar c=2\times10^{-4}$, $w_q=-2/3$, $r_0=0.3\,M$, and $M=1$. The energy corresponding to each orbit is indicated in the relevant panel and reported in Table~\ref{tab:orbits_fixed_L}.}
\label{fig:orbits_fixed_L}
\end{figure*}

We also construct a complementary catalog at fixed specific angular momentum $L=3.70\,M$, with the energy determined numerically to reproduce the desired rational winding numbers. The resulting trajectories are listed in Table~\ref{tab:orbits_fixed_L} and displayed in Fig.~\ref{fig:orbits_fixed_L}. This complementary construction allows us to investigate the same families of closed orbits while holding the angular momentum fixed and varying the energy. In contrast to the fixed-energy catalog, the radial extent of these trajectories is determined by the energy required to attain each target winding number at the adopted angular momentum.

\begin{table*}[t]
\centering
\caption{Periodic orbit catalog at fixed angular momentum $L=3.70\,M$, below the escape threshold $L_{\rm esc}=3.78584\,M$, for $\bar c=2\times10^{-4}$, $M=1$, $r_0=0.3\,M$, and $w_q=-2/3$. The triplets $(z,w,v)$ identify the closed trajectories shown in Fig.~\ref{fig:orbits_fixed_L}. The values of $E$ are rounded; the closure errors refer to the full-precision values.}
\label{tab:orbits_fixed_L}
\begin{ruledtabular}
\begin{tabular}{ccccccc}
$(z,w,v)$ & $q$ & $E$ & $r_p/M$ & $r_a/M$ & $T_{\rm coord}/M$ & Closure Error \\
\hline
$(1,1,0)$ & $1.00000$ & $0.9596601896$ & $5.5241$ & $19.0941$ & $449.902$ & $2.9\times10^{-13}$ \\
$(1,2,0)$ & $2.00000$ & $0.9633330586$ & $4.5534$ & $23.5506$ & $597.463$ & $1.3\times10^{-10}$ \\
$(1,3,0)$ & $3.00000$ & $0.9634149403$ & $4.4526$ & $23.6647$ & $658.689$ & $5.7\times10^{-10}$ \\
$(2,1,1)$ & $1.50000$ & $0.9628637319$ & $4.7622$ & $22.9113$ & $1108.938$ & $2.6\times10^{-11}$ \\
$(2,2,1)$ & $2.50000$ & $0.9634040706$ & $4.4802$ & $23.6495$ & $1257.938$ & $9.8\times10^{-09}$ \\
$(2,3,1)$ & $3.50000$ & $0.9634166093$ & $4.4419$ & $23.6671$ & $1376.277$ & $1.1\times10^{-07}$ \\
$(3,1,2)$ & $1.66667$ & $0.9631225478$ & $4.6658$ & $23.2607$ & $1715.035$ & $2.0\times10^{-10}$ \\
$(3,2,2)$ & $2.66667$ & $0.9634100365$ & $4.4680$ & $23.6579$ & $1916.835$ & $1.9\times10^{-09}$ \\
$(3,3,2)$ & $3.66667$ & $0.9634167500$ & $4.4401$ & $23.6673$ & $2093.828$ & $3.5\times10^{-08}$ \\
\end{tabular}
\end{ruledtabular}
\end{table*}

For the adopted angular momentum, $L=3.70\,M$, the numerical results place the relevant inner effective-potential barrier below the outer barrier, with $L<L_{\rm esc}=3.78584\,M$. The limiting energy for the bound trajectories is therefore associated with the inner barrier, $E_{\rm sep}=\sqrt{V_{\rm max}^{\rm in}}\simeq0.963417$, within the adopted effective-potential convention. As the target winding number increases, the required energy approaches this separatrix value, and the orbit spends progressively more time near the unstable circular-orbit region. The corresponding periapsis decreases, while the apoapsis increases toward approximately $23.67\,M$. This behavior is consistent with the increasing azimuthal advance accumulated during the near-periapsis motion and the strong sensitivity of the winding number to the orbital parameters near the separatrix.

The coordinate-time periods in the fixed-angular-momentum catalog range from approximately $449.9\,M$ for the $(1,1,0)$ configuration to $2093.8\,M$ for the $(3,3,2)$ configuration. Their increase reflects both the larger number of radial oscillations required for closure and the increasingly prolonged motion near periapsis as the separatrix is approached. The closure errors do not exceed $1.1\times10^{-7}$ across the catalog, indicating close numerical agreement with the prescribed rational winding numbers. As in the fixed-energy case, however, the rapid variation of the winding number near the separatrix makes the determination of higher-whirl configurations particularly sensitive to numerical precision.

The two catalogs together demonstrate that the rational winding-number formalism provides a systematic means of constructing and classifying closed timelike geodesics in the adopted Dymnikova black hole spacetime surrounded by a quintessence-like environment. At fixed energy, the angular momentum required for closure approaches the separatrix value as the whirl number increases, whereas at fixed angular momentum, the corresponding energy approaches the limiting value set by the inner effective-potential barrier. In both cases, the rational relationship between the radial and azimuthal motions determines the orbital topology, while the turning points and coordinate-time periods characterize the radial extent and temporal evolution of each trajectory. The numerical results further show that relatively small changes in the conserved orbital parameters can produce substantial changes in the winding number near the separatrix, emphasizing the importance of high-precision numerical integration when constructing closed zoom-whirl trajectories.

The Kiselev term also enlarges the periodic orbits. For the $(1,2,0)$ orbit at $E=0.955$, with the angular momenta listed in Table~\ref{tab:waveforms_snr}, increasing $\bar c$ from $0$ to $10^{-4}$ and $2\times10^{-4}$ moves the apoapsis from $13.31\,M$ to $14.32\,M$ and $15.54\,M$, while the periapsis decreases slightly from $4.889\,M$ to $4.849\,M$ and $4.814\,M$. The radial extent of the orbit therefore grows with $\bar c$, consistent with the trend found for other environmental modifications such as dark-matter halos~\cite{Alipour:2026esm}. Since the de Sitter core does not affect the orbits (Sec.~\ref{sec:metric}), this environmental trend is unchanged by the presence of a regular core.

\section{Gravitational-Wave Signatures of Periodic Orbits}
\label{sec:waveforms}

This section focuses on the gravitational radiation emitted by a particle moving on periodic timelike orbits around a Dymnikova black hole in a quintessence-like environment. Such orbital configurations are relevant to EMRIs, in which a stellar-mass compact object moves in the strong gravitational field of a supermassive black hole. These systems are among the most promising sources for future space-based gravitational-wave detectors, including LISA, Taiji, and TianQin~\cite{Hu:2017mde,Gong:2021gvw,LISA:2017pwj}. Gravitational waves from EMRIs probe the strong-field orbital dynamics and are sensitive to the spacetime geometry of the central black hole.
In the present model, the Kiselev contribution modifies the geodesic motion of the compact object and hence the structure of the periodic orbits. These modifications can propagate into the emitted waveform, providing a possible means of identifying the influence of the surrounding matter through its gravitational-wave signatures. Over long times, EMRI waveforms are modeled within the adiabatic approximation, in which the compact object moves through a slowly evolving sequence of geodesics because the radiation-reaction timescale is much longer than the orbital period~\cite{hughes2000evolution,Barack:2003fp,Isoyama:2021jjd}. Here we consider the waveform emitted along a single periodic geodesic and neglect radiation reaction, namely the backreaction of the emitted gravitational waves on the particle motion. The time over which this approximation holds for the near-separatrix orbits considered here is estimated in Sec.~\ref{sec:spectra}.

To construct the gravitational waveforms associated with the periodic orbits, we adopt the numerical-kludge prescription \cite{Babak:2006uv}. The procedure is implemented in two steps. First, the trajectory of the compact object is obtained by numerically integrating the timelike geodesic equations of the Dymnikova black hole in the quintessence-like environment. The resulting relativistic orbit is then used as the source of gravitational radiation, which is evaluated at leading quadrupole order. In this way, the strong-field orbital dynamics determined by the parameters of the background are retained, while the wave generation is treated within the standard quadrupole approximation. This semi-relativistic approach has been widely used to model gravitational-wave signals from EMRIs \cite{Barack:2003fp, Gair:2004iv, Hughes:2000ssa}. In terms of the mass quadrupole moment $I_{ij}$, the metric perturbation $h_{ij}$ in the radiation zone is given by the quadrupole formula~\cite{poisson2014gravity}

\begin{equation}
h_{ij}=\frac{1}{\mathcal{N}}\,\ddot{I}_{ij},
\label{eq:quadrupoleGW}
\end{equation}
where $\mathcal{N}=\frac{c^{4}D_L}{2G}$, $G=c=1$ with $D_L$ indicate the luminosity distance to the source. The trajectory $Z^{i}(t)$ of the compact object is obtained by numerically integrating the timelike geodesic equations of the Dymnikova black hole in the quintessence-like environment and is subsequently used to construct the
gravitational-wave signal. For a compact object of mass $m$ moving along $Z^{i}(t)$, the mass quadrupole moment is written as~\cite{Thorne:1980ru}

\begin{equation}
I^{ij}=m \int d^{3}x\,x^{i}x^{j}\,\delta^{(3)}\!\left[x^{i}-Z^{i}(t)\right].
\label{eq:quadrupole}
\end{equation}
The geodesic equations are solved in the Schwarzschild-like coordinates $(t,r,\theta,\phi)$ of Eq.~\eqref{eq:metric}, whereas the quadrupole radiation formula is most conveniently evaluated in a Cartesian representation
of the source trajectory. Following the numerical-kludge prescription, we introduce the auxiliary Cartesian coordinates
\begin{equation}
x=r\sin\theta\cos\phi,\qquad
y=r\sin\theta\sin\phi,\qquad
z=r\cos\theta .
\label{eq:Cartesian}
\end{equation}
For the equatorial periodic orbits considered here, $\theta=\pi/2$, so that
\begin{equation}
x=r\cos\phi,\qquad
y=r\sin\phi,\qquad
z=0.
\label{eq:Cartesian_equatorial}
\end{equation}
The functions $r(t)$ and $\phi(t)$ obtained from the timelike geodesic equations therefore determine the Cartesian trajectory used in the quadrupole calculation. The
corresponding position, velocity, and acceleration are then employed to construct the metric perturbation $h_{ij}$ and, subsequently, the two gravitational-wave polarizations.
The Cartesian representation of the orbit is used to construct the mass quadrupole moment $I_{ij}$, from which the gravitational-wave metric perturbation is obtained. The corresponding metric perturbation is obtained from the second time derivative of $I_{ij}$. For a compact object of mass
$m$, one finds
\begin{equation}
h_{ij} = \frac{m}{\mathcal{N}} \left(a_i x_j+a_j x_i+2v_i v_j\right),
\label{eq:hijCartesian}
\end{equation}
where $v_i=dx_i/dt$ and $a_i=d^2x_i/dt^2$ are the Cartesian velocity and acceleration components of the compact object, respectively, and $\mathcal{N}=c^4 D_L/(2G)$. The parameters of the background enter the waveform through their influence on the geodesic trajectory and, consequently, on the Cartesian position, velocity, and acceleration of the compact object. This construction follows the numerical-kludge prescription commonly employed in modeling gravitational-wave signals from EMRIs
\cite{Gair:2004iv, Barack:2003fp,Babak:2006uv,Hughes:2000ssa}.

To describe the gravitational-wave signal measured by a distant observer, we introduce an observer-adapted Cartesian frame $(X,Y,Z)$ centered on the black hole. The direction of the observer with respect to the source frame $(x,y,z)$ is specified by the inclination angle $\iota$ and the azimuthal angle $\zeta$ ~\cite{Barack:2003fp,Babak:2006uv,Hughes:2000ssa}. The metric perturbation $h_{ij}$ obtained in the source frame is then projected onto the transverse plane of the observer frame to determine the two gravitational-wave polarizations. The corresponding orthonormal basis vectors, expressed in the $(x,y,z)$ coordinates, are

\begin{align}
\hat{\mathbf e}_{X}
&=
(\cos\zeta,-\sin\zeta,0),
\label{eq:eX}\\
\hat{\mathbf e}_{Y}
&=
(\cos\iota\sin\zeta,
 \cos\iota\cos\zeta,
 -\sin\iota),
\label{eq:eY}\\
\hat{\mathbf e}_{Z}
&=
(\sin\iota\sin\zeta,
 \sin\iota\cos\zeta,
 \cos\iota).
\label{eq:eZ}
\end{align}
The two gravitational-wave polarizations, $h_{+}$ and $h_{\times}$, are obtained by projecting the metric perturbation $h_{ij}$ given in Eq.~(\ref{eq:hijCartesian}) onto the detector-adapted frame,
\begin{align}
h_{+}&=\frac{1}{2}
\left(e_X^{i}e_X^{j}-e_Y^{i}e_Y^{j}\right)h_{ij},
\label{eq:hplus}\\
h_{\times}&=\frac{1}{2}\left(e_X^{i}e_Y^{j}+e_Y^{i}e_X^{j}\right)h_{ij}.
\label{eq:hcross}
\end{align}
The two polarization modes may also be written in terms of the
projected components of $h_{ij}$ in the observer-adapted frame.
Introducing $h_{\zeta\zeta}$, $h_{\iota\iota}$, and
$h_{\iota\zeta}$, we have
\begin{equation}
h_{+}
=
\frac{1}{2}
\left(
h_{\zeta\zeta}-h_{\iota\iota}
\right),
\qquad
h_{\times}=h_{\iota\zeta}.
\label{eq:polarizations}
\end{equation}

Also, the components determined as \cite{Babak:2006uv}
\begin{eqnarray}
h_{\zeta\zeta}&=& h_{xx}\cos^{2}\zeta-h_{xy}\sin 2\zeta+h_{yy}\sin^{2}\zeta ,
\label{eq:hzetazeta}
\\
h_{\iota\iota}&=&\cos^{2}\iota\left(h_{xx}\sin^{2}\zeta+h_{xy}\sin 2\zeta+h_{yy}\cos^{2}\zeta\right)
\nonumber\\&&+h_{zz}\sin^{2}\iota-\sin 2\iota\left(h_{xz}\sin\zeta+h_{yz}\cos\zeta\right),
\label{eq:hiotaiota}
\\h_{\iota\zeta}&=&\cos\iota\left[\frac{1}{2}h_{xx}\sin 2\zeta+h_{xy}\cos 2\zeta-\frac{1}{2}h_{yy}\sin 2\zeta\right]\nonumber\\&&+\sin\iota\left(h_{yz}\sin\zeta-h_{xz}\cos\zeta\right).
\label{eq:hiotazeta}
\end{eqnarray}

For the waveform calculations, we consider a compact object of mass $m=10\,M_{\odot}$ orbiting a black hole of mass $M=10^{6}\,M_{\odot}$ at a luminosity distance $D_L=200\,{\rm Mpc}$, viewed at $\iota=\zeta=\pi/4$. All orbits are taken from the fixed-energy catalog of Sec.~\ref{sec:orbits} ($E=0.955$), with the angular momenta listed in Table~\ref{tab:waveforms_snr}. Besides the baseline value $\bar c=2\times10^{-4}$, we consider the $(1,2,0)$ orbit for $\bar c=0$ and $10^{-4}$, with $L$ recomputed in each case so that $q=2$.

\begin{figure*}[t]
\centering
\includegraphics[width=\linewidth]{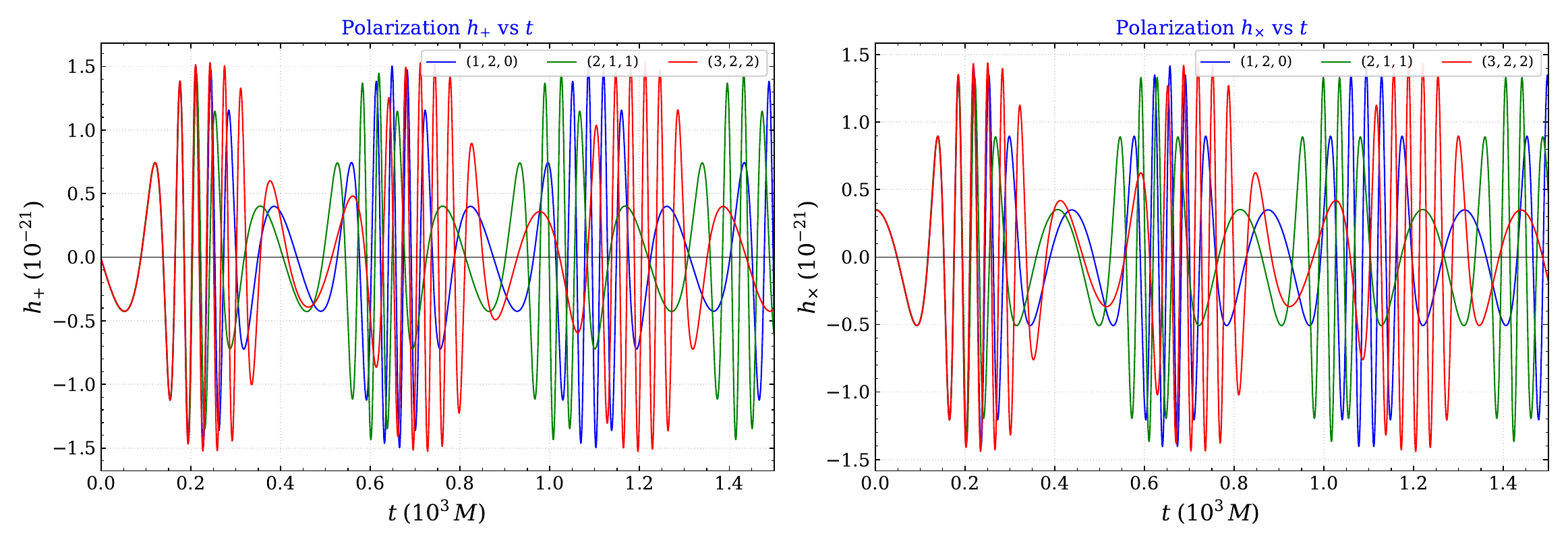}
\caption{Plus (left) and cross (right) polarizations of the numerical-kludge waveforms for the $(1,2,0)$, $(2,1,1)$, and $(3,2,2)$ orbits at $E=0.955$ and $\bar c=2\times10^{-4}$, as functions of the coordinate time $t$, for $M=10^{6}\,M_\odot$, $m=10\,M_\odot$, $D_L=200\,\mathrm{Mpc}$, and $\iota=\zeta=\pi/4$. The integration starts at apoapsis.}
\label{fig:waveforms_orbits}
\end{figure*}

\begin{figure*}[t]
\centering
\includegraphics[width=\linewidth]{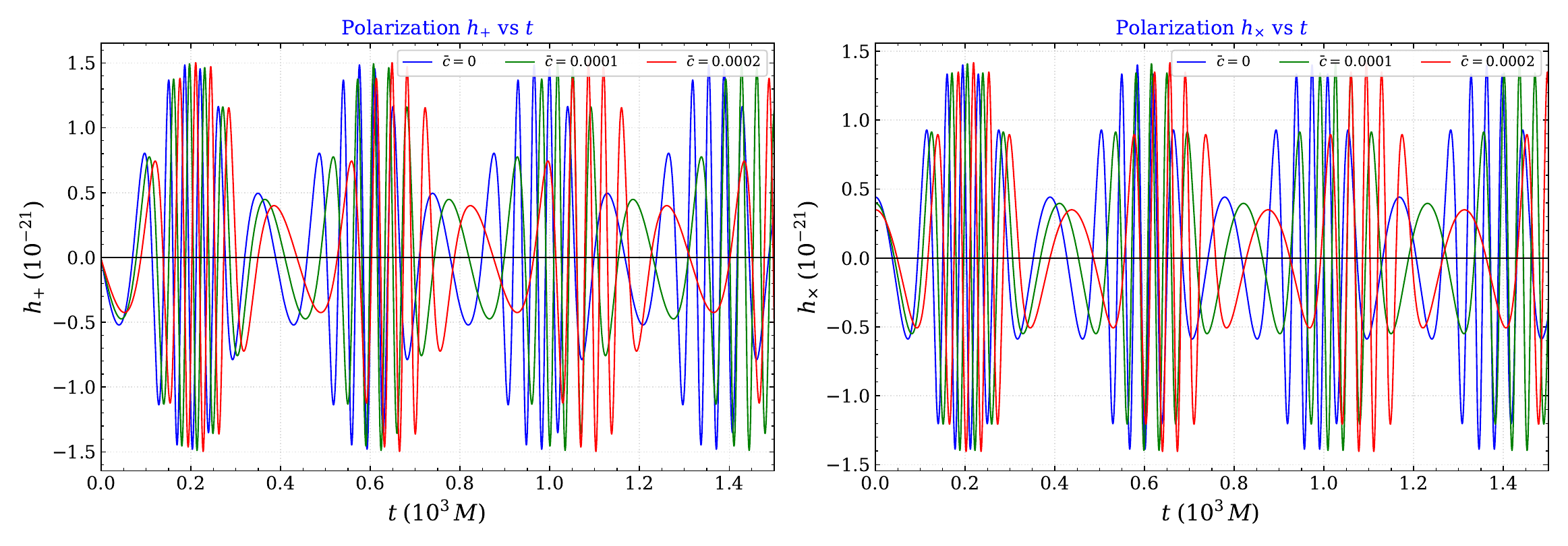}
\caption{Plus (left) and cross (right) polarizations of the $(1,2,0)$ orbit at $E=0.955$ for $\bar c=0$, $10^{-4}$, and $2\times10^{-4}$, with the remaining parameters as in Fig.~\ref{fig:waveforms_orbits}.}
\label{fig:waveforms_cbar}
\end{figure*}

The resulting plus and cross polarizations are shown in Fig.~\ref{fig:waveforms_orbits} for the $(1,2,0)$, $(2,1,1)$, and $(3,2,2)$ orbits, and in Fig.~\ref{fig:waveforms_cbar} for the $(1,2,0)$ orbit at three values of $\bar c$. Each waveform alternates between slowly varying stretches emitted during the zoom phase near apoapsis and bursts of rapid oscillations emitted during the whirl around periapsis, where the strain reaches its maximum of about $1.5\times10^{-21}$. For $z=1$ the bursts repeat once per radial period, whereas for $z=2$ and $z=3$ the pattern repeats only after $z$ radial periods, because successive periapsis passages occur at different orientations. Increasing $\bar c$ lengthens the interval between bursts, which is the time-domain counterpart of the frequency shift discussed in Sec.~\ref{sec:spectra}.

\section{Harmonic Spectra, Characteristic Strain, and Spaceborne Detectability}
\label{sec:spectra}

Because the zoom-whirl orbits considered in our catalog correspond to exactly closed periodic trajectories with coordinate-time period $T_{\rm orb}$, the associated gravitational waveforms satisfy $h_{+,\times}(t+T_{\rm orb})=h_{+,\times}(t)$. Their frequency-domain representations therefore consist of discrete harmonics at integer multiples of the fundamental orbital frequency,
\begin{equation}
f_n=n f_0=\frac{n}{T_{\rm orb}}, \qquad n=1,2,3,\ldots,
\label{eq:harmonics}
\end{equation}
rather than a continuous distribution of frequencies. The corresponding complex Fourier-series coefficients are calculated over one complete orbital period according to
\begin{equation}
\tilde{h}_{+,\times,n}
=
\frac{1}{T_{\rm orb}}
\int_0^{T_{\rm orb}}
h_{+,\times}(t)e^{2\pi i f_n t}\,dt.
\label{eq:fourier_series}
\end{equation}
In our numerical implementation, these coefficients are evaluated using a discrete Fourier transform normalized by the total number of sampling points, $N$, such that $\tilde{h}_n=\mathrm{FFT}(h)/N$. These normalized coefficients characterize the harmonic content of the periodic waveform and are independent of the observational integration duration, provided that the underlying orbital parameters and waveform normalization remain fixed.

\begin{figure*}[t]
\centering
\includegraphics[width=\linewidth]{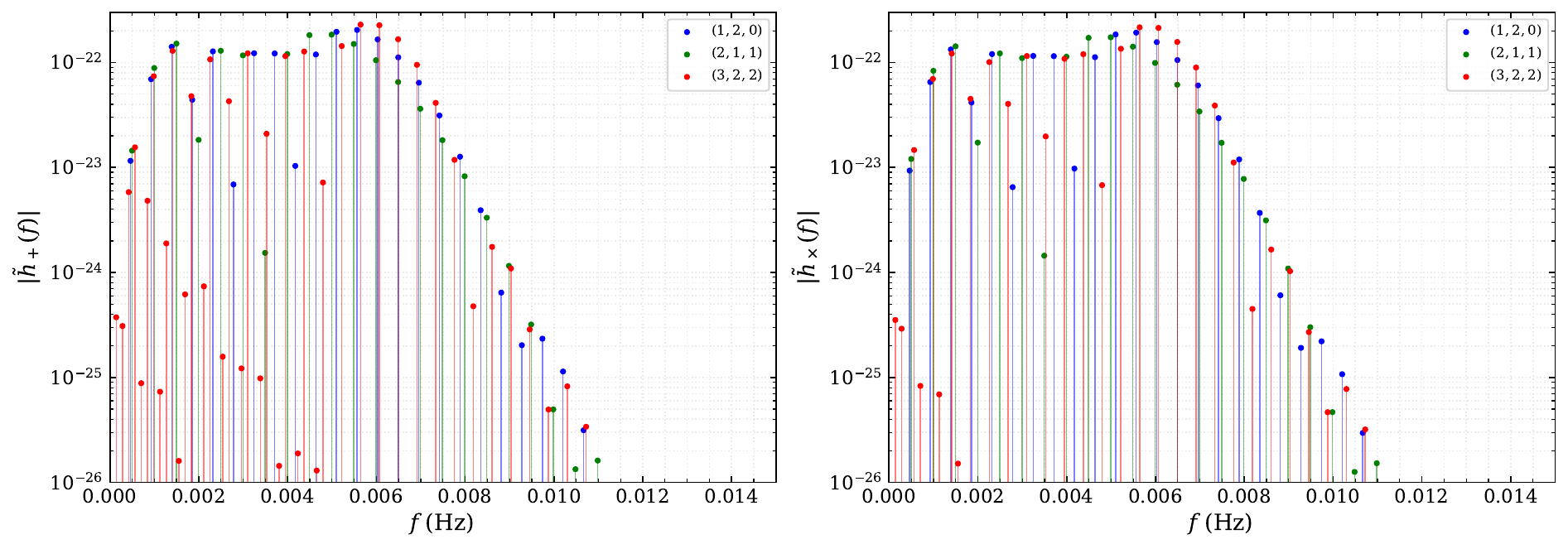}
\caption{Discrete Fourier-series harmonic spectra $|\tilde h_{+,\times}(f)|$ of the zoom-whirl waveforms shown in Fig.~\ref{fig:waveforms_orbits}, for $M=10^{6}\,M_\odot$, $m=10\,M_\odot$, $D_L=200\,\mathrm{Mpc}$, and $\iota=\zeta=\pi/4$. The spectral lines at $f_n=n/T_{\rm orb}$ form harmonic combs whose spacing and amplitude distributions encode the periodic orbital dynamics and the associated $(z,w,v)$ orbital configurations. The strongest lines are the $m=2$ harmonics $f=2f_\phi+kf_r$; the weaker lines between them are $m=0$ and retrograde $m=-2$ harmonics (see text).}
\label{fig:spectra_orbits}
\end{figure*}

The resulting harmonic spectra for the representative zoom-whirl configurations are shown in Fig.~\ref{fig:spectra_orbits}. The discrete spectral lines form a structured harmonic comb whose spacing is determined by the fundamental frequency $f_0$, while their amplitudes encode the temporal structure of the gravitational radiation. In particular, the distribution of power among the harmonics reflects the orbital dynamics, including the prolonged motion near periapsis associated with the relativistic whirl phase.

The spectra exhibit a broad distribution of harmonic power rather than the concentration around a single dominant harmonic characteristic of nearly circular orbital motion. For the configurations examined here, the radiation extends from the fundamental frequencies, typically of order $10^{-4}\,\mathrm{Hz}$, to about $10\,\mathrm{mHz}$. The spectral envelope reaches its maximum between $5.0$ and $5.6\,\mathrm{mHz}$ for all three orbits, which corresponds to the harmonic indices $n=12$, $20$, and $40$ for the $(1,2,0)$, $(2,1,1)$, and $(3,2,2)$ configurations, respectively. The location of the peak is therefore set by the periapsis whirl rather than by $f_0$, which is why the peak index grows with the zoom number. This behavior illustrates how the nonuniform orbital motion of zoom-whirl trajectories produces a richer harmonic structure than that associated with nearly circular binaries.

The structure of the comb follows from the two fundamental frequencies of the orbit. At quadrupole order, an equatorial orbit radiates only at the frequencies $f_{mk}=mf_\phi+kf_r$ with $m\in\{0,\pm2\}$ and integer $k$, where $f_r$ and $f_\phi$ are the radial and azimuthal frequencies. For a closed orbit, $f_r=zf_0$ and $f_\phi=(z+zw+v)f_0$, so every $f_{mk}$ is an integer multiple of $f_0$. For the $(1,2,0)$ configuration, the orbital period is approximately $2156.16\,\mathrm{s}$ and $f_0=f_r\simeq4.6379\times10^{-4}\,\mathrm{Hz}$, so every harmonic $n$ can be populated. For the $(2,1,1)$ orbit, $f_r=2f_0$ and $f_\phi=5f_0$, so only even harmonics appear. The $(3,2,2)$ configuration has a longer orbital period of approximately $7087.47\,\mathrm{s}$ and a lower fundamental frequency of $1.4109\times10^{-4}\,\mathrm{Hz}$, with $f_r=3f_0$ and $f_\phi=11f_0$. Its dominant $m=2$ lines occupy the harmonics $n\equiv1 \pmod 3$, while the much weaker $m=0$ and retrograde $m=-2$ lines occupy $n\equiv0$ and $n\equiv2 \pmod 3$, respectively. Although its fundamental frequency is lower, the strong lines of the $(3,2,2)$ orbit are therefore spaced by $f_r\simeq4.2\times10^{-4}\,\mathrm{Hz}$, comparable to the $(1,2,0)$ case. The denser appearance of its comb reflects the longer closure period rather than a finer distribution of the radiated power.

\begin{figure*}[t]
\centering
\includegraphics[width=\linewidth]{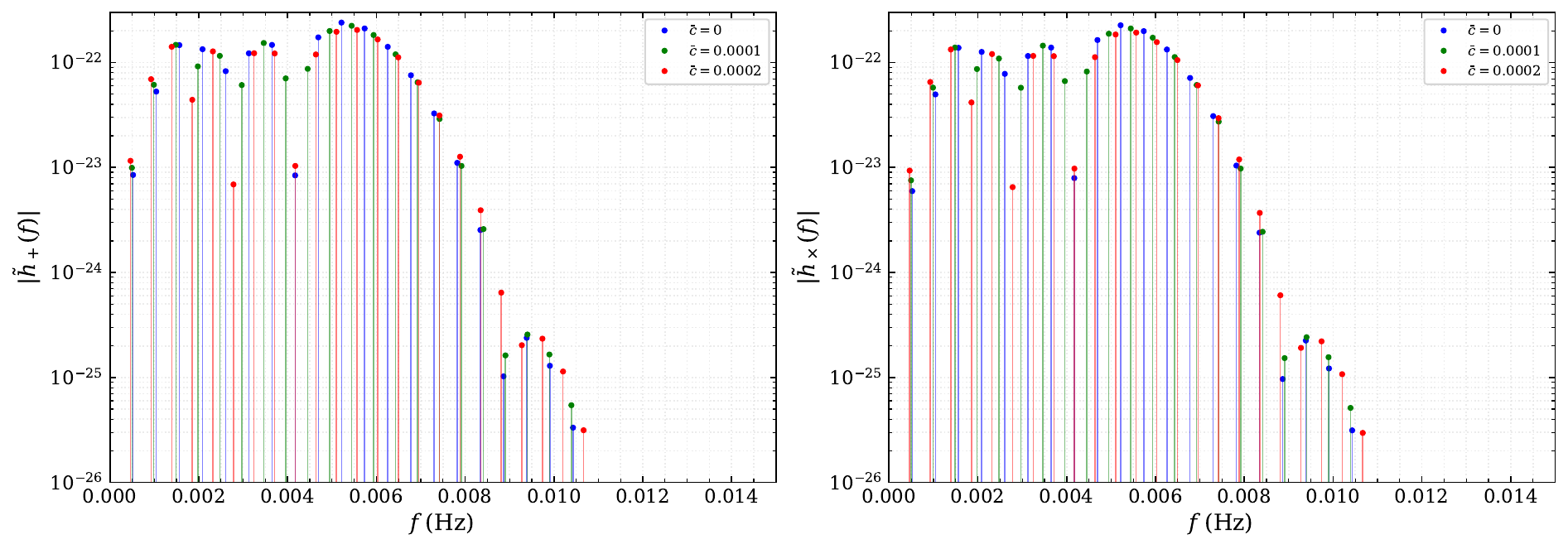}
\caption{Fourier-series spectra of the $(1,2,0)$ orbit for different environment parameters, $\bar{c}=0$ (blue), $10^{-4}$ (green), and $2\times10^{-4}$ (red), with the source parameters of Fig.~\ref{fig:spectra_orbits}. Increasing $\bar{c}$ lengthens the orbital period and shifts the fundamental frequency and its harmonics toward lower frequencies.}
\label{fig:spectra_cbar}
\end{figure*}

The influence of the environment parameter $\bar{c}$ on the harmonic structure is illustrated in Fig.~\ref{fig:spectra_cbar}. For the $(1,2,0)$ orbit, increasing $\bar{c}$ from $0$ to $10^{-4}$ and $2\times10^{-4}$ increases the orbital period from $1917.81\,\mathrm{s}$ to $2020.87\,\mathrm{s}$ and $2156.16\,\mathrm{s}$, respectively. The corresponding fundamental frequency decreases from $5.2143\times10^{-4}\,\mathrm{Hz}$ to $4.9484\times10^{-4}\,\mathrm{Hz}$ and $4.6379\times10^{-4}\,\mathrm{Hz}$. Since every harmonic satisfies $f_n=n/T_{\rm orb}$, this period increase shifts the spectral lines toward lower frequencies and reduces their separation. The resulting spectral displacement provides a potential means of investigating how modifications to the background spacetime affect the orbital dynamics and the associated gravitational-wave spectrum. Because all frequencies scale as $1/M$, however, a fractional change of the period of this size is exactly degenerate with a change of the black hole mass by the same fraction, and the comparison at fixed $E$ and fixed $(z,w,v)$ also changes $L$. The frequency shift alone therefore does not identify $\bar c$. Distinguishing $\bar c$ from $M$ and the orbital parameters requires the full harmonic pattern, for example through a mismatch or Fisher-matrix analysis over $M$, $E$, $L$, and the extrinsic parameters, which we leave for future work.

To assess the detectability of these periodic signals with spaceborne gravitational-wave observatories, we construct the characteristic strain using the coherent signal-to-noise ratio (SNR) accumulated over a finite observation time $T_{\rm obs}$. For a detector characterized by a one-sided noise power spectral density $S_n(f)$, the contribution of the $n$th harmonic to the optimal matched-filtering SNR is~\cite{Larson:1999we}
\begin{equation}
\mathrm{SNR}_n^2
=
\frac{4T_{\rm obs}
\left(
|\tilde{h}_{+,n}|^2+
|\tilde{h}_{\times,n}|^2
\right)}
{S_n(f_n)}.
\label{eq:snr_n}
\end{equation}
Here, the Fourier coefficients are defined using the normalization in Eq.~\eqref{eq:fourier_series}, and the expression assumes that the harmonic remains phase coherent throughout the observation. Comparing Eq.~\eqref{eq:snr_n} with the standard characteristic-strain relation,
\begin{equation}
\mathrm{SNR}_n^2
=
\frac{h_c^2(f_n)}{f_n S_n(f_n)},
\end{equation}
gives
\begin{equation}
h_c(f_n)
=
2\sqrt{T_{\rm obs}f_n}
\sqrt{
|\tilde{h}_{+,n}|^2+
|\tilde{h}_{\times,n}|^2
}.
\label{eq:hc_formula}
\end{equation}
The characteristic strain therefore depends explicitly on the coherent observation time, scaling as $\sqrt{T_{\rm obs}}$ for a strictly periodic signal with fixed harmonic amplitudes. This scaling follows from the coherent accumulation of signal power and corresponds to an SNR proportional to $\sqrt{T_{\rm obs}}$ when the detector noise and source frequency remain unchanged.

In the present analysis, we adopt an observation time of $T_{\rm obs}=7.63\,\mathrm{days}$, which spans about $306$ radial periods of the $(1,2,0)$ orbit. The coherent-comb picture requires the orbit, and hence $f_0$ and the harmonic amplitudes, to remain fixed over $T_{\rm obs}$. To test this, we evaluated the orbit-averaged quadrupole fluxes of energy and angular momentum along the $(1,2,0)$ orbit for $m/M=10^{-5}$ and combined them with the numerically computed derivatives $\partial q/\partial E$ and $\partial q/\partial L$. Radiation reaction changes the winding number by about $1.7\times10^{-3}$ per radial period, so that $q$ shifts by $0.01$ within about six orbits, and the dominant harmonic ($n=12$) accumulates a phase error of one radian after roughly $7\,\mathrm{h}$. A linear extrapolation of the same fluxes brings the orbit to the separatrix within about four days, because near-separatrix orbits are the most sensitive to changes in $E$ and $L$. The orbit therefore does not remain on a single periodic geodesic for the whole of $T_{\rm obs}$. Since the optimal SNR depends mainly on the total signal power accumulated in band, we expect the SNRs below to remain indicative of the order of magnitude. The discrete comb, the $\sqrt{T_{\rm obs}}$ scaling of individual lines, and the line positions should, however, be understood as properties of the instantaneous orbit. A consistent treatment requires evolving the orbit adiabatically through a sequence of geodesics~\cite{hughes2000evolution,Isoyama:2021jjd}, which we leave for future work.

The total coherent SNR is obtained by summing the contributions from all harmonics falling within the detector frequency band $[f_{\rm lo},f_{\rm hi}]$. Denoting the corresponding maximum harmonic index by $n_{\rm max}$, we obtain
\begin{equation}
\begin{aligned}
\mathrm{SNR}
&=
\left[
\sum_{n=1}^{n_{\rm max}}
\frac{h_c^2(f_n)}{f_nS_n(f_n)}
\right]^{1/2}
\\
&=
\left[
4T_{\rm obs}
\sum_{n=1}^{n_{\rm max}}
\frac{
|\tilde{h}_{+,n}|^2+
|\tilde{h}_{\times,n}|^2
}
{S_n(f_n)}
\right]^{1/2}.
\end{aligned}
\label{eq:snr_total}
\end{equation}
This expression accounts for the combined contribution of the individual harmonics, weighted by the detector noise at their respective frequencies. Combined with the sky-averaged noise curves introduced below, Eqs.~\eqref{eq:snr_n}--\eqref{eq:snr_total} give the SNR averaged over sky location and polarization angle for a source with the fixed inclination $\iota$ and azimuth $\zeta$ adopted in Sec.~\ref{sec:waveforms}. Consequently, detectability depends not only on the overall waveform amplitude but also on the distribution of harmonic power relative to the frequency-dependent detector sensitivity.

We evaluate the detectability of the waveforms using analytical noise power spectral densities for three proposed spaceborne gravitational-wave observatories: LISA, Taiji, and TianQin. For LISA, we adopt an arm length of $L=2.5\times10^9\,\mathrm{m}$, a transfer frequency of $f_*=19.09\,\mathrm{mHz}$, an optical metrology noise amplitude of $P_{\rm oms}^{1/2}=15\,\mathrm{pm}/\sqrt{\mathrm{Hz}}$, and an acceleration noise amplitude of $P_{\rm acc}^{1/2}=3\,\mathrm{fm\,s^{-2}}/\sqrt{\mathrm{Hz}}$, following the noise model of Ref.~\cite{Robson:2018ifk}. For Taiji, we use the same functional form with an arm length of $L=3.0\times10^9\,\mathrm{m}$, a transfer frequency $f_*=c/(2\pi L)\simeq15.9\,\mathrm{mHz}$, an optical metrology noise amplitude of $P_{\rm oms}^{1/2}=8\,\mathrm{pm}/\sqrt{\mathrm{Hz}}$, and the same acceleration noise amplitude, following Ref.~\cite{Ruan:2018tsw}. TianQin is modeled as a geocentric constellation with an arm length of $L=\sqrt{3}\times10^8\,\mathrm{m}$, with sensitivity primarily targeting gravitational-wave frequencies in the approximate range $10^{-4}$--$1\,\mathrm{Hz}$~\cite{TianQin:2015yph}. We use its sky-averaged sensitivity~\cite{TianQin:2015yph,Wang:2019TianQinMBHB}
\begin{equation}
\begin{split}
S_n^{\rm TQ}(f)={}&\frac{10}{3L^2}\left[\frac{4S_a}{(2\pi f)^4}\left(1+\frac{10^{-4}\,\mathrm{Hz}}{f}\right)+S_x\right]\\
&\times\left[1+0.6\left(\frac{f}{f_*}\right)^2\right],
\end{split}
\label{eq:tianqin_psd}
\end{equation}
with $S_a^{1/2}=10^{-15}\,\mathrm{m\,s^{-2}}/\sqrt{\mathrm{Hz}}$, $S_x^{1/2}=1\,\mathrm{pm}/\sqrt{\mathrm{Hz}}$, and $f_*=c/(2\pi L)\simeq0.28\,\mathrm{Hz}$. The factor $10/3$ places this curve on the same sky-averaged footing as the LISA and Taiji models of Refs.~\cite{Robson:2018ifk,Ruan:2018tsw}; omitting it would overestimate the TianQin SNR by a factor $\sqrt{10/3}\simeq1.83$. The LISA and Taiji curves do not include the unresolved Galactic foreground. Adding the six-month foreground model of Ref.~\cite{Robson:2018ifk} lowers the LISA SNRs of the $(1,2,0)$, $(2,1,1)$, and $(3,2,2)$ orbits from $74.8$, $65.9$, and $83.5$ to $64.2$, $50.5$, and $75.0$, respectively. These detector models allow us to compare the harmonic content of the waveforms with the expected instrumental noise across the relevant frequency range.

\begin{figure*}[t]
\centering
\includegraphics[width=\linewidth]{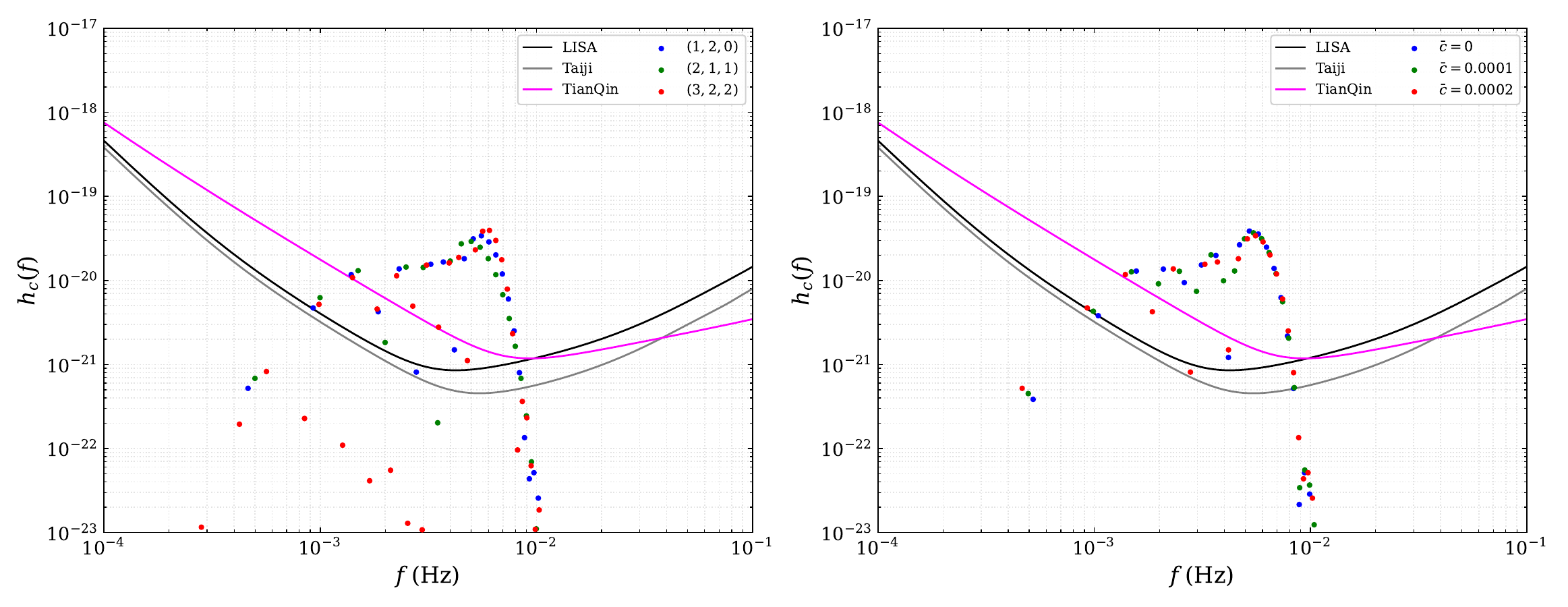}
\caption{Characteristic strain $h_c(f_n)$ of the periodic EMRI waveforms compared with the sky-averaged effective sensitivity curves $\sqrt{fS_n(f)}$ of LISA (black), Taiji (grey), and TianQin (magenta), the latter from Eq.~\eqref{eq:tianqin_psd}, for $T_{\rm obs}=7.63\,\mathrm{days}$, $M=10^6\,M_\odot$, $m=10\,M_\odot$, and $D_L=200\,\mathrm{Mpc}$. The left panel compares different orbital configurations at fixed $E=0.955$ and $\bar{c}=2\times10^{-4}$, while the right panel shows the $(1,2,0)$ configuration for different values of $\bar{c}$.}
\label{fig:characteristic_strain}
\end{figure*}

Fig.~\ref{fig:characteristic_strain} presents the resulting characteristic-strain spectra for the adopted source parameters, $M=10^6\,M_\odot$, $m=10\,M_\odot$, and $D_L=200\,\mathrm{Mpc}$, with $T_{\rm obs}=7.63\,\mathrm{days}$. The left panel compares different orbital configurations at fixed $E=0.955$ and $\bar{c}=2\times10^{-4}$, whereas the right panel illustrates the dependence of the $(1,2,0)$ waveform on the environment parameter. The discrete strain amplitudes are compared with the effective sensitivity curves $\sqrt{fS_n(f)}$ of LISA, Taiji, and TianQin. This comparison identifies the harmonics that contribute most strongly to the coherent SNR and illustrates the extent to which the different orbital configurations overlap the most sensitive frequency regions of each detector.

The corresponding orbital parameters, fundamental frequencies, peak plus-polarization strains, and detector SNRs are summarized in Table~\ref{tab:waveforms_snr}. The results show that the considered configurations produce distinct orbital periods and fundamental frequencies, while their peak strain amplitudes remain of comparable magnitude. For the adopted source masses and luminosity distance, the maximum plus-polarization amplitudes are approximately $1.45\times10^{-21}$--$1.53\times10^{-21}$. The differences in the accumulated SNRs therefore reflect the combined effects of the harmonic amplitude distributions, the orbital frequencies, and the frequency-dependent noise characteristics of the detectors.

\begin{table*}[t]
\centering
\caption{Gravitational-wave parameters, fundamental frequencies, peak strain amplitudes, and coherent SNRs for LISA, Taiji, and TianQin, calculated for $M=10^6\,M_\odot$, $m=10\,M_\odot$, $D_L=200\,\mathrm{Mpc}$, and $T_{\rm obs}=7.63\,\mathrm{days}$.}
\label{tab:waveforms_snr}
\begin{ruledtabular}
\begin{tabular}{lcccccccr}
Case & $L/M$ & $T_{\rm orb}/M$ & $T_{\rm orb}$ (s) & $f_0$ (Hz) & $\max|h_+|$ & $\mathrm{SNR}_{\rm LISA}$ & $\mathrm{SNR}_{\rm Taiji}$ & $\mathrm{SNR}_{\rm TianQin}$ \\
\hline
$(1,2,0)$ & $3.619753603$ & $437.74$ & $2156.16$ & $4.6379\times10^{-4}$ & $1.5022\times10^{-21}$ & $74.8$ & $142.9$ & $42.3$ \\
$(2,1,1)$ & $3.625049983$ & $813.33$ & $4006.15$ & $2.4962\times10^{-4}$ & $1.4462\times10^{-21}$ & $65.9$ & $122.1$ & $33.5$ \\
$(3,2,2)$ & $3.618719308$ & $1438.89$ & $7087.47$ & $1.4109\times10^{-4}$ & $1.5283\times10^{-21}$ & $83.5$ & $162.6$ & $50.6$ \\
\hline
$\bar{c}=0$ & $3.603969725$ & $389.35$ & $1917.81$ & $5.2143\times10^{-4}$ & $1.4852\times10^{-21}$ & $80.1$ & $151.8$ & $44.0$ \\
$\bar{c}=10^{-4}$ & $3.611885072$ & $410.28$ & $2020.87$ & $4.9484\times10^{-4}$ & $1.4942\times10^{-21}$ & $77.7$ & $147.9$ & $43.4$ \\
$\bar{c}=2\times10^{-4}$ & $3.619753603$ & $437.74$ & $2156.16$ & $4.6379\times10^{-4}$ & $1.5022\times10^{-21}$ & $74.8$ & $142.9$ & $42.3$ \\
\end{tabular}
\end{ruledtabular}
\end{table*}

As shown in Table~\ref{tab:waveforms_snr}, Taiji yields the largest SNRs among the three detector configurations, with values ranging from approximately $122$ to $163$. LISA produces SNRs between approximately $66$ and $84$, whereas TianQin yields values between approximately $34$ and $51$. Under the adopted noise models, source parameters, and observation time, these results indicate that all three observatories could achieve substantial matched-filtering SNRs for the modeled signals. The ordering follows the detector sensitivities near $5\,\mathrm{mHz}$, where most of the harmonic power lies. There, the amplitude spectral density is about $6.5\times10^{-21}\,\mathrm{Hz^{-1/2}}$ for Taiji, $1.2\times10^{-20}\,\mathrm{Hz^{-1/2}}$ for LISA, and $2.4\times10^{-20}\,\mathrm{Hz^{-1/2}}$ for TianQin, whose shorter arms make it less sensitive than LISA below about $10\,\mathrm{mHz}$.

The comparison between orbital configurations further demonstrates that the SNR cannot be inferred directly from the peak waveform amplitude. For example, the $(3,2,2)$ configuration has a peak plus-polarization amplitude of $1.5283\times10^{-21}$ and yields SNRs of $83.5$, $162.6$, and $50.6$ for LISA, Taiji, and TianQin, respectively. These values exceed those of the $(2,1,1)$ configuration, despite the broadly comparable peak strain amplitudes. The difference arises because the total SNR depends on the complete harmonic spectrum and the detector noise evaluated at each harmonic frequency, as expressed in Eq.~\eqref{eq:snr_total}. Thus, the orbital topology influences detectability through both the characteristic frequencies and the distribution of gravitational-wave power among the harmonics.

The dependence on the environment parameter provides a complementary illustration of this effect. For the $(1,2,0)$ configuration, increasing $\bar{c}$ from $0$ to $2\times10^{-4}$ reduces the fundamental frequency from $5.2143\times10^{-4}\,\mathrm{Hz}$ to $4.6379\times10^{-4}\,\mathrm{Hz}$ and increases the orbital period by approximately $12.4\%$. Over the same parameter range, the LISA SNR decreases from $80.1$ to $74.8$, while the Taiji SNR decreases from $151.8$ to $142.9$. The corresponding TianQin SNR decreases from $44.0$ to $42.3$. These changes of a few percent measure how loud the signal is, not whether $\bar{c}$ can be distinguished from a change in $M$; as discussed above, that question requires a mismatch or Fisher-matrix analysis. The changes are consistent with the combined influence of the frequency displacement, the harmonic amplitude distribution, and the detector noise curves. Although acceleration noise generally becomes increasingly important toward lower frequencies, the magnitude of the SNR variation cannot be attributed to a single noise component without evaluating the complete adopted noise model across all contributing harmonics.

In summary, the harmonic spectra, characteristic-strain distributions, and integrated SNRs demonstrate that the zoom-whirl configurations considered here produce structured gravitational-wave signals with potentially significant detectability for LISA, Taiji, and TianQin under the adopted source and detector assumptions. The orbital topology determines which harmonics of the closure frequency are populated and influences the distribution of power across the frequency spectrum, while variations in the environment parameter modify the orbital period and systematically displace the harmonic frequencies. These effects establish a connection between the underlying orbital dynamics and the observable spectral properties of the emitted radiation. Nevertheless, the extent to which the resulting spectral differences can be used to constrain the background spacetime will ultimately depend on parameter degeneracies, waveform-model accuracy, detector response, and the robustness of the predicted signals under a more complete treatment of orbital evolution.

\section{Conclusions}
\label{sec:concl}

We have studied equatorial timelike geodesics and the associated gravitational radiation in the spacetime of a Dymnikova regular black hole surrounded by a quintessence-like environment, modeled as a Kiselev-type anisotropic fluid with $w_q=-2/3$. Periodic orbits were classified by the triplet $(z,w,v)$, and their numerical-kludge waveforms, harmonic spectra, characteristic strain, and signal-to-noise ratios were computed for LISA, Taiji, and TianQin. The main results are summarized as follows:

\begin{itemize}

\item \textbf{Background geometry:} The Kiselev term moves the event horizon, the photon sphere, and the ISCO slightly outward, to $r_h\simeq 2.0016\,M$, $r_{\rm ph}\simeq 3.0018\,M$, and $r_{\rm isco}\simeq6.045\,M$ for $\bar c=2\times10^{-4}$, introduces an outermost stable circular orbit and an outer horizon, and makes the spacetime non-asymptotically flat. The adopted values of $\bar c$ correspond to a dense local environment rather than to cosmological dark energy.

\item \textbf{Screening of the core:} For every core radius compatible with a horizon ($r_0\lesssim1.14\,M$), the de Sitter-core factor $e^{-r^3/r_*^3}$ is below $2\times10^{-15}$ at the radii probed by bound orbits. The orbits and waveforms are therefore indistinguishable from those of a Schwarzschild black hole in the same Kiselev background, and all departures from the Schwarzschild case found here are driven by $\bar c$.

\item \textbf{Winding number and separatrix:} The winding number $q$ grows logarithmically as the orbit approaches the separatrix. Increasing $\bar c$ shifts the separatrix: at $E=0.955$ the limiting angular momentum rises from $L_{\rm sep}\simeq 3.6028\,M$ for $\bar c=0$ to $L_{\rm sep}\simeq 3.6186\,M$ for $\bar c=2\times10^{-4}$, while at fixed $L=3.70\,M$ the separatrix energy decreases with $\bar c$.

\item \textbf{Periodic-orbit catalogs:} Closed zoom-whirl orbits with $z,w\in\{1,2,3\}$ were constructed at fixed energy $E=0.955$ and at fixed angular momentum $L=3.70\,M$, with closure errors no larger than $2.4\times10^{-7}$. Higher whirl numbers place the orbit ever closer to the separatrix, so that the required $L$ (or $E$) values crowd into a very narrow interval and must be determined to high precision. The coordinate-time periods range from $376\,M$ to $1628\,M$ in the fixed-energy catalog and from $450\,M$ to $2094\,M$ in the fixed-angular-momentum catalog.

\item \textbf{Effect of $\bar c$ on the orbits:} For the $(1,2,0)$ orbit at $E=0.955$, raising $\bar c$ from $0$ to $2\times10^{-4}$ lengthens the closed-orbit period by about $12.4\%$, from $389.35\,M$ to $437.74\,M$, and moves the apoapsis outward from $13.31\,M$ to $15.54\,M$. The orbits are therefore enlarged, in line with the trend reported for other environmental modifications. For $M=10^6\,M_\odot$ the fundamental frequency falls from $5.2143\times10^{-4}$\,Hz to $4.6379\times10^{-4}$\,Hz, and the entire harmonic spectrum shifts to lower frequencies.

\item \textbf{Harmonic structure:} Because the motion is strongly nonuniform, the waveforms carry power over many harmonics rather than in a single dominant line. For all configurations considered, the spectral power peaks between $5.0$ and $5.6$\,mHz, a frequency set by the periapsis whirl, and extends to about $10$\,mHz, inside the most sensitive band of the three detectors. The strongest lines are the $m=2$ harmonics $2f_\phi+kf_r$, spaced by the radial frequency.

\item \textbf{Detectability:} For $M=10^6\,M_\odot$, $m=10\,M_\odot$, $D_L=200$\,Mpc, and $T_{\rm obs}=7.63$\,days, the peak plus-polarization strain lies between $1.45\times10^{-21}$ and $1.53\times10^{-21}$. The SNRs lie between $66$ and $84$ for LISA, between $122$ and $163$ for Taiji, and between $34$ and $51$ for TianQin, with all three detectors described by sky-averaged noise curves. Configurations with similar peak strain can differ appreciably in SNR, because the SNR depends on how the harmonic power is distributed relative to the detector noise.

\item \textbf{Dependence on $\bar c$ and degeneracy:} For the $(1,2,0)$ orbit, increasing $\bar c$ from $0$ to $2\times10^{-4}$ lowers the SNR modestly, from $80.1$ to $74.8$ for LISA and from $151.8$ to $142.9$ for Taiji, as the harmonics shift to lower frequencies. Because all frequencies scale as $1/M$, this shift is degenerate with a change of the black hole mass, so the SNR change does not by itself show that $\bar c$ is measurable.

\item \textbf{Radiation reaction:} Quadrupole fluxes along the $(1,2,0)$ orbit change its winding number by about $1.7\times10^{-3}$ per radial period for $m/M=10^{-5}$, and the dominant harmonic dephases by one radian within roughly $7$\,h. Near-separatrix periodic orbits are therefore short-lived, and the coherent-comb description holds only over a small fraction of the adopted $T_{\rm obs}$.

\item \textbf{Limitations and Future Directions:} The analysis treats the compact object as a test particle on a geodesic, neglects radiation reaction, and uses quadrupole-order kludge waveforms for equatorial orbits in a static background. Whether $\bar c$ can be measured, rather than absorbed into the mass and orbital parameters, requires a mismatch or Fisher-matrix analysis. Natural extensions are the radiation-reaction-driven evolution through sequences of periodic orbits, inclined orbits, and rotating generalizations of the background.

\end{itemize}

\begin{acknowledgments}
RU acknowledges the support from Inter University Center for Astronomy \& Astrophysics (IUCAA), Pune under its Visiting Associateship Programme.
\end{acknowledgments}

\appendix

\begin{figure*}[t]
\centering
\includegraphics[width=\linewidth]{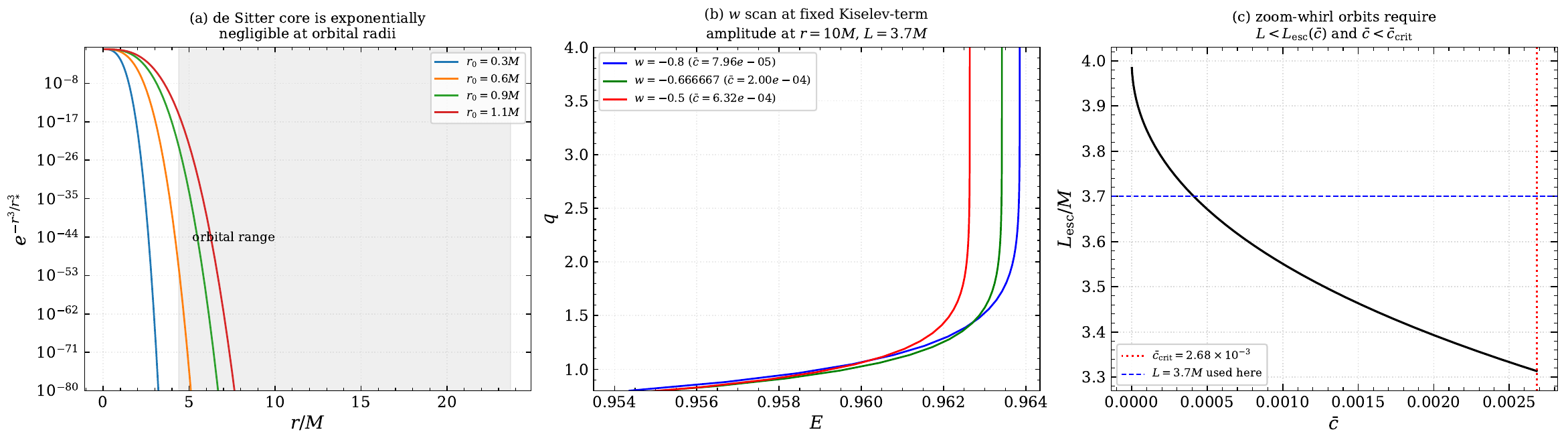}
\caption{Robustness of the orbital results. (a) De Sitter-core factor $e^{-r^3/r_*^3}$ for $r_0=0.3$, $0.6$, $0.9$, and $1.1\,M$; the shaded band marks the radial range of the periodic orbits. (b) Winding number $q$ versus $E$ at $L=3.7\,M$ for three values of the equation-of-state parameter (denoted $w$ in the legend, $w_q$ in the text), at fixed Kiselev term at $r=10\,M$. (c) Escape threshold $L_{\rm esc}$ versus $\bar c$; the dashed line marks $L=3.7\,M$ used in Table~\ref{tab:orbits_fixed_L}, and the dotted line marks $\bar c_{\rm crit}$, at which the ISCO and OSCO merge.}
\label{fig:supp}
\end{figure*}

\section{Robustness of the orbital results: core radius, equation of state, and escape threshold}
\label{app:checks}

The results of the main text were obtained for a single core radius, $r_0=0.3\,M$, a single equation-of-state parameter, $w_q=-2/3$, and, in the fixed-angular-momentum catalog, a single angular momentum, $L=3.70\,M$. In this appendix, we examine how far the conclusions depend on these choices. We consider three questions: (i) whether the de Sitter core can influence the bound orbits for any core radius compatible with a horizon; (ii) whether the divergence of the winding number near the separatrix persists for other values of $w_q$; and (iii) for which values of $\bar{c}$ the adopted angular momentum lies below the escape threshold $L_{\rm esc}$. Here, $L_{\rm esc}$ denotes the angular momentum at which the inner and outer maxima of $V_{\rm eff}$ are equal. For $L<L_{\rm esc}$, the inner barrier is the lower of the two, so a bound orbit can approach the inner separatrix and develop zoom-whirl behavior. For $L>L_{\rm esc}$, the particle instead escapes over the outer barrier before this separatrix is reached.

Figure~\ref{fig:supp} collects three checks that support the analysis of the main text. Panel (a) shows the de Sitter-core factor $e^{-r^3/r_*^3}$ as a function of radius for several core radii up to $r_0=1.1\,M$, close to the largest value compatible with a horizon. In the orbital range, shaded in the figure, the factor is negligible for all of them, which is the basis of the statement in Sec.~\ref{sec:metric} that the core does not affect the orbits. Panel (b) shows the winding number at fixed $L=3.7\,M$ for $w_q=-0.8$, $-2/3$, and $-0.5$, with $\bar c$ chosen in each case so that the Kiselev term has the same value at $r=10\,M$ as in the baseline model; the qualitative behavior near the separatrix does not depend on the choice of $w_q$. Panel (c) shows the escape threshold $L_{\rm esc}$ as a function of $\bar{c}$. Outside the core and for $w_q=-2/3$, the condition that the two maxima of $V_{\rm eff}$ have equal height can be solved in closed form,
\begin{equation}
L_{\rm esc}=\frac{4M}{1+4M\sqrt{\bar{c}}},
\label{eq:Lesc}
\end{equation}
which gives $L_{\rm esc}=3.78584\,M$ for $\bar{c}=2\times10^{-4}$ and shows that the adopted value $L=3.70\,M$ lies below the threshold for $\bar{c}<4.11\times10^{-4}$. The dotted line marks the critical value
\begin{equation}
\bar{c}_{\rm crit}=\frac{3-2\sqrt{2}}{64\,M^{2}}\simeq2.68\times10^{-3}\,M^{-2},
\label{eq:ccrit}
\end{equation}
at which the ISCO and the OSCO merge at $r=8\,M$. No stable circular orbits, and hence no bound periodic orbits, exist for $\bar{c}\geq\bar{c}_{\rm crit}$. The values used in this work are smaller than $\bar{c}_{\rm crit}$ by more than a factor of ten.

\newpage
\bibliography{reference}

\end{document}